\documentclass[12pt]{scrartcl}

\usepackage[]{amsmath, amssymb,amsfonts,amsthm,mathtools,braket,color,enumerate,stmaryrd}

\usepackage{hhline}
\usepackage{url}
\usepackage{here}
\usepackage{tikz}
\usepackage{tikz-cd}
\usepackage{hyperref}
\usepackage {threeparttable}
\usepackage{multirow}
\usepackage{makecell}
\usepackage{cellspace}
\usepackage{float}
\hypersetup{
  colorlinks   = true, 
  urlcolor     = blue, 
  linkcolor    = blue, 
  citecolor   = red 
}
\usetikzlibrary{decorations}
\usetikzlibrary{arrows}
\tikzstyle{v} = [circle, draw, inner sep=2pt, minimum size=3pt, fill=black]
\tikzstyle{l} = [rectangle, draw, rounded corners]

\theoremstyle{plain}
\newtheorem{theorem}{Theorem}[section]
\newtheorem{lemma}[theorem]{Lemma}
\newtheorem{proposition}[theorem]{Proposition}
\newtheorem{corollary}[theorem]{Corollary}

\theoremstyle{remark}

\theoremstyle{definition}
\newtheorem{definition}[theorem]{Definition}

\newtheorem{example}[theorem]{Example}

\newtheorem{remark}[theorem]{Remark}

\begin{document}

\title{Coding-theoretic characterizations of GAPN functions}
\author{
Masamichi Kuroda
\thanks{
Faculty of Engineering, Nippon Bunri University, Oita 870-0397, Japan. \\
Email: kurodamm@nbu.ac.jp
} 
}

\date{}

\maketitle

\begin{abstract} 
A classical result characterizes monomial almost perfect nonlinear (APN) functions in characteristic $2$ in terms of the minimum distance of an associated binary cyclic code.
We extend this result to generalized almost perfect nonlinear (GAPN) functions in arbitrary characteristic $p$.
For $n \geq 2$, a function on $\mathbb{F}_{p^n}$ is a GAPN function if and only if an associated subcode of a generalized Reed--Muller code has minimum distance greater than $2p$.
When $\gcd(n,p-1)=1$, we obtain a second characterization in terms of the ability of another linear code to correct all error patterns that are constant on the non-zero points of an affine $\mathbb{F}_p$-line in $\mathbb{F}_{p^n}$ and zero elsewhere.
Using a geometric characterization of $p$-exceptional monomial GAPN functions, we show that either coding condition, imposed for infinitely many extension degrees, characterizes the same class of monomials.
We also relate the two codes to the cyclic codes constructed by Wang, Xiang and Feng using Ding's method.
\end{abstract}



\tableofcontents

\section{Introduction} \label{sec: intro}

Let $p$ be a prime number, let $n$ be a positive integer and put $q \coloneqq p^n$.
Fix an algebraic closure $\overline{\mathbb{F}_p}$ of $\mathbb{F}_p$, and denote its subfield of order $q$ by $\mathbb{F}_q$.

\begin{definition}\label{def:GAPN}
\begin{enumerate}[(i)]
\item 
A function $f \colon \mathbb{F}_q \to \mathbb{F}_q$ is called an
\textit{almost perfect nonlinear} (\textit{APN}) function if, for any 
$a \in \mathbb{F}_q^\times$ and any $b \in \mathbb{F}_q$, the inequality 
\[
\#\Set{ x \in \mathbb{F}_q | D_a f(x) \coloneqq f(x+a)-f(x) = b } \leq 2
\]
holds (see \cite[Section~2]{Nyberg1994differentially} for even $p$ and \cite[Section~1]{DMMPW2003} for odd $p$).

\item 
A function $f \colon \mathbb{F}_q \to \mathbb{F}_q$ is called a
\textit{generalized almost perfect nonlinear} (\textit{GAPN}) function if, for any $a \in \mathbb{F}_q^\times$ and any $b \in \mathbb{F}_q$, the inequality 
\[
\#\Set{ x \in \mathbb{F}_q | GD_a f(x) \coloneqq \sum_{j \in \mathbb{F}_p} f(x+ja) = b } \leq p
\]
holds (see \cite[Definition~1.1]{KT2017}). 

\item 
A polynomial $f \in \mathbb{F}_p[x]$ is called a
\textit{$p$-exceptional APN function} (resp.\ a \textit{$p$-exceptional GAPN function})
if it induces an APN function (resp.\ a GAPN function) on $\mathbb{F}_{q}$
for infinitely many positive integers $n$ (see \cite[Definition~1.3]{KM2026}).
\end{enumerate}
\end{definition}

APN functions in characteristic~$2$ are highly nonlinear functions that have been widely studied in cryptography and coding theory (see, for example, \cite{CCZ1998}).
In odd characteristic, APN functions have different algebraic properties from those in characteristic $2$.
This motivated Kuroda and Tsujie to introduce GAPN functions as a generalization of APN functions in characteristic $2$ to arbitrary characteristic.
Indeed, when $p=2$, the GAPN and APN properties coincide.
In odd characteristic, the authors of \cite{DMMPW2003} define an APN function to be a function of differential uniformity exactly two.
In this paper, we use the convention in Definition~\ref{def:GAPN}(i), which allows differential uniformity at most two.

In characteristic $2$, a classical result characterizes monomial APN functions by two equivalent conditions, one in terms of error correction and the other in terms of minimum distance.
Both conditions involve the same binary cyclic code.
We extend them to GAPN functions in arbitrary characteristic by associating two linear codes with a function $f \colon \mathbb{F}_q \to \mathbb{F}_q$.
Wang, Xiang and Feng~\cite[Section~5]{WXF2026} used Ding's method~\cite[Section~3.1]{Ding2013} to construct cyclic codes from GAPN functions over finite fields.
We also compare their construction with ours.

Throughout this paper, we denote the minimum distance of a linear code $C$ by $d_{\min}(C)$.
We use the convention that $d_{\min}(\{0\})=\infty$.
We say that $C$ \emph{corrects} a prescribed set $\mathcal{E}$ of error patterns if, for any codeword $c \in C$ and any $e \in \mathcal{E}$, the transmitted codeword $c$ can be uniquely recovered from the received word $c+e$.
For each subset $A$ of a coordinate set $I$, let $\mathbf{1}_A$ denote the vector indexed by $I$ whose entries are $1$ on $A$ and $0$ elsewhere.
We recall the basic definitions and results from coding theory in Subsection~\ref{subsec:coding theory}.

\subsection{Monomial APN functions and binary cyclic codes}
\label{subsec:APN code}

We first recall how syndromes relate the APN property of monomial functions in characteristic $2$ to the correction of up to two errors.

Let $p=2$, let $n>3$ and put $q \coloneqq 2^n$.
Let $d$ be an odd integer with $3 \leq d < q-1$ and put $f_d(x) \coloneqq x^d \in \mathbb{F}_2[x]$. 
Fix a primitive element $\alpha$ of $\mathbb{F}_q$.
For each $\beta \in \mathbb{F}_q$, let $m_\beta(Z)$ denote the monic minimal polynomial of $\beta$ over $\mathbb{F}_2$.
Let $C_{d,n}^{(2)}$ be the binary cyclic code of length $q-1$ with generator polynomial $m_\alpha(Z)m_{\alpha^d}(Z)$.
With the coordinates indexed by $\mathbb{F}_q^\times$ and ordered as $\alpha^0$, $\alpha^1$, $\ldots$, $\alpha^{q-2}$, the equality
\begin{align*}
C^{(2)}_{d,n}
=
\Set{
  c=(c_x)_{x \in \mathbb{F}_q^\times} \in \mathbb{F}_2^{\mathbb{F}_q^\times}
  |
  \sum_{x \in \mathbb{F}_q^\times} c_x x = \sum_{x \in \mathbb{F}_q^\times} c_x x^d = 0
}
\end{align*}
holds. 
Thus, a syndrome map for $C^{(2)}_{d,n}$ is given by
\begin{align*}
S \colon \mathbb{F}_2^{\mathbb{F}_q^\times} \longrightarrow \mathbb{F}_q \times \mathbb{F}_q,
\quad
c=(c_x)_{x \in \mathbb{F}_q^\times} \longmapsto
\left( \sum_{x \in \mathbb{F}_q^\times} c_x x,\, \sum_{x \in \mathbb{F}_q^\times} c_x x^d \right).
\end{align*}
Let 
\begin{align*}
\mathcal{H}_{n,2}^{(2),\times}
\coloneqq
\Set{ e \in \mathbb{F}_2^{\mathbb{F}_q^\times} | \operatorname{wt}(e) \leq 2 }
\end{align*}
be the set of all error patterns of weight at most two.
For each $u \in \mathbb{F}_q$ and each $v \in \mathbb{F}_q$ with $u \ne v$, put
\begin{align*}
e_{\{u,v\}}
\coloneqq
\mathbf{1}_{\{u,v\}\setminus\{0\}}
\in \mathbb{F}_2^{\mathbb{F}_q^\times}.
\end{align*}
Then
\begin{align*}
\mathcal{H}_{n,2}^{(2),\times}
=
\{0\} \sqcup
\Set{ e_{\{u,v\}} | u,v \in \mathbb{F}_q,\ u \ne v }.
\end{align*}
Put $a \coloneqq u+v \in \mathbb{F}_q^\times$. 
Then
\begin{align*}
S(e_{\{u,v\}})
=(u+v,u^d+v^d)=(a,D_a f_d(u)).
\end{align*}
These equalities relate the APN property of $f_d$ to the error-correcting capability of $C^{(2)}_{d,n}$.
Indeed, since $D_a f_d(u)=D_a f_d(u+a)$, the function $f_d$ is an APN function on $\mathbb{F}_q$ if and only if, for any $a \ne 0$, the error patterns corresponding to distinct unordered pairs $\{u,u+a\}$ have distinct syndromes.
Moreover, a linear code corrects all error patterns of weight at most two if and only if its minimum distance is at least five.
This yields the following classical result.

\begin{theorem}[{\cite[Theorem~5(i)--(ii)]{CCZ1998}}]
\label{thm:APN code}
Let $n>3$, put $q \coloneqq 2^n$ and let $d$ be an odd integer with
$3 \leq d < q-1$.
Then the following are equivalent:
\begin{enumerate}[(i)]
\item
$f_d(x)=x^d$ is an APN function on $\mathbb{F}_q$;
\item
$C^{(2)}_{d,n}$ corrects $\mathcal{H}_{n,2}^{(2),\times}$;
\item
$d_{\min}(C^{(2)}_{d,n}) \geq 5$.
\end{enumerate}
\end{theorem}

Carlet, Charpin and Zinoviev~\cite[Theorem~5(i)--(ii)]{CCZ1998} gave the minimum distance criterion more generally for any function $f \colon \mathbb{F}_q \to \mathbb{F}_q$ with $f(0)=0$.
Here, we focus on monomial functions to explain the connection between exceptional numbers and $2$-exceptional monomial APN functions. 
An odd integer $d \geq 3$ is called an \emph{exceptional number} if $d_{\min}(C^{(2)}_{d,n}) \geq 5$ for infinitely many positive integers $n$.
The classification of exceptional numbers is a classical problem in coding theory.
Theorem~\ref{thm:APN code} shows that this problem reduces to the classification of $2$-exceptional monomial APN functions.
In 2011, Hernando and McGuire~\cite{HM2011} completed this classification, showing that the exceptional numbers are precisely the Gold numbers $2^i+1$ $(i \geq 1)$ and the Kasami--Welch numbers $2^{2i}-2^i+1$ $(i \geq 1)$.
For odd prime numbers $p$, the classification of $p$-exceptional monomial GAPN functions remains open.

\subsection{Generalization to arbitrary characteristic}
\label{subsec:GAPN code}

In this subsection, we extend Theorem~\ref{thm:APN code} to GAPN functions in arbitrary characteristic.

Let $p$ be a prime number, let $n \geq 2$ be an integer and put $q \coloneqq p^n$. 
Let $f \colon \mathbb{F}_q \to \mathbb{F}_q$ be a function.
For a positive integer $d$, put $f_d(x) \coloneqq x^d \in \mathbb{F}_p[x]$.
We first extend the connection between the APN property and error correction in Theorem~\ref{thm:APN code} to GAPN functions.
To this end, we associate with $f$ the following $p$-ary linear code of length $q-1$:
\begin{align*}
E^{(p)}_{f,n}
\coloneqq
\Set{
  c=(c_x)_{x \in \mathbb{F}_q^\times} \in \mathbb{F}_p^{\mathbb{F}_q^\times}
  |
  \sum_{x \in \mathbb{F}_q^\times} c_x x^{p-1}
  =
  \sum_{x \in \mathbb{F}_q^\times} c_x \bigl(f(x)-f(0)\bigr)
  = 0
}.
\end{align*}
Put $E^{(p)}_{d,n} \coloneqq E^{(p)}_{f_d,n}$.
Then $E^{(p)}_{d,n}$ is cyclic, and the equality  $E^{(2)}_{d,n}=C^{(2)}_{d,n}$ holds whenever the hypotheses of Theorem~\ref{thm:APN code} hold (see Corollary~\ref{cor:cyclic monomial} and Example~\ref{ex:E2}).
A syndrome map for $E^{(p)}_{f,n}$ is given by
\begin{gather*}
S^{(p)}_{f,n} \colon \mathbb{F}_p^{\mathbb{F}_q^\times} \longrightarrow
\mathbb{F}_q \times \mathbb{F}_q,
\quad
c=(c_x)_{x \in \mathbb{F}_q^\times} \longmapsto
\left(
  \sum_{x \in \mathbb{F}_q^\times} c_x x^{p-1},
  \sum_{x \in \mathbb{F}_q^\times} c_x \bigl(f(x)-f(0)\bigr)
\right).
\end{gather*}
An affine $\mathbb{F}_p$-line in $\mathbb{F}_q$ is a set of the form $L=b+a\mathbb{F}_p$, where $a \in \mathbb{F}_q^\times$ and $b \in \mathbb{F}_q$.
We call $a\mathbb{F}_p$ the direction of $L$ and say that two such lines are parallel if they have the same
direction.
For each $\lambda \in \mathbb{F}_p^\times$ and each affine $\mathbb{F}_p$-line $L$, put $e_{\lambda,L} \coloneqq \lambda \mathbf{1}_{L\setminus\{0\}} \in \mathbb{F}_p^{\mathbb{F}_q^\times}$.
We consider the following set of error patterns:
\begin{align*}
\mathcal{E}^{(p)}_n
\coloneqq
\{0\} \sqcup
\Set{
  e_{\lambda,L} \in \mathbb{F}_p^{\mathbb{F}_q^\times}
  |
  \lambda \in \mathbb{F}_p^\times,\ 
  L \text{ is an affine $\mathbb{F}_p$-line in $\mathbb{F}_q$}
}.
\end{align*}
When $p=2$, the equality $\mathcal{E}^{(2)}_n = \mathcal{H}^{(2),\times}_{n,2}$ holds (see Example~\ref{ex:err2}).
For any $\lambda \in \mathbb{F}_p^\times$ and any affine $\mathbb{F}_p$-line $L=b+a\mathbb{F}_p$, the syndrome of $e_{\lambda,L}$ is given by
\begin{align*}
S^{(p)}_{f,n}(e_{\lambda,L})
=
\left(-\lambda a^{p-1},\, \lambda GD_a f(b)\right).
\end{align*}
This equality generalizes the binary syndrome formula for $C_{d,n}^{(2)}$ in Subsection~\ref{subsec:APN code}.
When $\gcd(n,p-1)=1$, the first component determines both $\lambda$ and the direction of $L$.
The second component is $\lambda$ times the sum of $f$ over $L$ since $GD_a f(b)=\sum_{x\in L} f(x)$.
In odd characteristic, the minimum distance of $E^{(p)}_{f,n}$ alone does not characterize the GAPN property in general (see Remark~\ref{rem:min dis and GAPN}).

To extend the equivalence of conditions~(i) and~(iii) in Theorem~\ref{thm:APN code}, we introduce a second code.
Let $R^{(p)}_n$ denote the $p$-ary generalized Reed--Muller code of order $(n-1)(p-1)-1$ in $n$ variables.
We associate with $f$ the following $p$-ary linear code of length $q$:
\begin{align*}
B^{(p)}_{f,n}
\coloneqq
\Set{
  c=(c_x)_{x \in \mathbb{F}_q} \in R^{(p)}_n
  |
  \sum_{x \in \mathbb{F}_q} c_x f(x) = 0
}.
\end{align*}
Put $B^{(p)}_{d,n} \coloneqq B^{(p)}_{f_d,n}$.
The choice of $R_n^{(p)}$ is motivated by the form of its
minimum-weight codewords.
These are precisely the vectors $\lambda(\mathbf{1}_{L_1}-\mathbf{1}_{L_2})$, where $\lambda \in \mathbb{F}_p^\times$ and $L_1$ and $L_2$
are distinct parallel affine $\mathbb{F}_p$-lines (see Lemma~\ref{lem:rmwords}).
Such a word belongs to $B_{f,n}^{(p)}$ if and only if the sums of $f$ over $L_1$ and $L_2$ coincide.
When $p=2$, the code $B_{d,n}^{(2)}$ is obtained from $E_{d,n}^{(2)}$ by adjoining an overall parity-check coordinate to each codeword (see Proposition~\ref{prop:puncturing}(iii)).
Thus, under the hypotheses of Theorem~\ref{thm:APN code}, the condition $d_{\min}(C^{(2)}_{d,n})=d_{\min}(E^{(2)}_{d,n}) \geq 5$ is equivalent to the condition $d_{\min}(B^{(2)}_{d,n})>4$.

Using these two codes, we obtain a coding-theoretic characterization of GAPN functions for a fixed extension degree.
The following theorem generalizes Theorem~\ref{thm:APN code} to arbitrary characteristic.

\begin{theorem}\label{thm:GAPN code}
Let $p$ be a prime number, let $n \geq 2$ be an integer and put
$q \coloneqq p^n$.
For a function $f \colon \mathbb{F}_q \to \mathbb{F}_q$,
consider the following three conditions:
\begin{enumerate}[(i)]
\item $f$ is a GAPN function on $\mathbb{F}_q$;
\item $E^{(p)}_{f,n}$ corrects $\mathcal{E}^{(p)}_n$;
\item $d_{\min}(B^{(p)}_{f,n})>2p$.
\end{enumerate}
Then the following hold:
\begin{enumerate}[(a)]
\item if $\gcd(n,p-1)=1$, then the condition (i) implies the condition (ii);
\item the condition (ii) implies the condition (i);
\item the conditions (i) and (iii) are equivalent.
\end{enumerate}
\end{theorem}

We now fix a positive integer $d$ and consider different extension degrees $n$.
Theorem~\ref{thm:GAPN code}(c) immediately gives a minimum distance criterion for $p$-exceptionality.
On the other hand, to obtain the corresponding error-correction criterion from Theorem~\ref{thm:GAPN code}(a), we need infinitely many integers $n$ for which $f_d$ is a GAPN function on $\mathbb{F}_q$ and $\gcd(n,p-1)=1$.
For a $p$-exceptional monomial GAPN function, the geometric characterization below allows us to take any sufficiently large prime number $n$ (see Corollary~\ref{cor:prime}).
Kuroda and Mitsui~\cite[Theorem~1.6]{KM2026} gave the following geometric characterization (see Proposition~\ref{prop:geom charct p-excep GAPN}).
The monomial $f_d$ is a $p$-exceptional GAPN function if and only if the polynomial $\psi_d \in \mathbb{F}_p[x,y]$ is non-zero and has no absolutely irreducible factor defined over $\mathbb{F}_p$.
Here, $\psi_d$ is given in Definition~\ref{def:psi}.
For example, when $p \nmid d$, the equality 
\begin{align*}
\psi_d(x,y)
=
\frac{GD_1 f_d(x)-GD_1 f_d(y)}{(x-y)^p-(x-y)}
\end{align*}
holds. 
When $\psi_d \ne 0$, put
\begin{align*}
M(\psi_d)
\coloneqq
\max\Set{
  \deg \psi_d,\,
  \frac{\deg \psi_d(\deg \psi_d-1)}{2}
}.
\end{align*}
Combining this geometric characterization with Theorem~\ref{thm:GAPN code}, we obtain the following result.

\begin{theorem}\label{thm:excep GAPN code}
Let $p$ be a prime number and let $d$ be a positive integer.
\begin{enumerate}[(i)]
\item
The following three conditions are equivalent:
\begin{enumerate}[(a)]
\item $f_d$ is a $p$-exceptional monomial GAPN function;
\item $E^{(p)}_{d,n}$ corrects $\mathcal{E}^{(p)}_n$
for infinitely many integers $n \geq 2$;
\item $d_{\min}(B^{(p)}_{d,n})>2p$ for infinitely many integers $n \geq 2$.
\end{enumerate}
\item
Assume that one of the equivalent conditions in (i) holds.
Then, for any prime number $n$ with $n>\max\{p,M(\psi_d)\}$, the following hold:
\begin{enumerate}[(a)]
\item
$E^{(p)}_{d,n}$ corrects $\mathcal{E}^{(p)}_n$ and has redundancy $2n$.
In particular, it has minimum redundancy among all $p$-ary cyclic codes of length $q-1$ that correct $\mathcal{E}^{(p)}_n$;
\item
$d_{\min}(B^{(p)}_{d,n})>2p$.
\end{enumerate}
\end{enumerate}
\end{theorem}

Theorem~\ref{thm:excep GAPN code}(i) gives two coding-theoretic formulations of the classification problem for $p$-exceptional monomial GAPN functions.
When $p \geq 5$, the cyclic code $E_{d,n}^{(p)}$ of minimum redundancy in Theorem~\ref{thm:excep GAPN code}(ii)(a) has minimum distance $3$ (see Corollary~\ref{cor:parameter E}).
Thus, its unique decoding radius is one.
Nevertheless, it corrects $\mathcal{E}_n^{(p)}$, and any non-zero error pattern in $\mathcal{E}_n^{(p)}$ has weight $p-1$ or $p$.

\subsection{Organization of the paper}
\label{subsec:contents}

The remainder of the paper is organized as follows.
In Section~\ref{sec:preliminaries}, we recall the definitions and results on nonlinear functions over finite fields and on error-correcting codes that we use throughout the paper.
In Section~\ref{sec:main 1}, we prove Theorem~\ref{thm:GAPN code}, which is our first main result.
We relate the two codes by puncturing and determine the largest cyclic subcodes of $E_{f,n}^{(p)}$ and
$\pi_0(B_{f,n}^{(p)})$, where $\pi_0$ denotes the puncturing map that deletes the coordinate indexed by $0$.
We also characterize generalized extended affine (GEA) equivalence in terms of affine coordinate permutations of the associated Reed--Muller subcodes.
In Section~\ref{sec:main 2}, we give a lower bound on the redundancy of cyclic codes that correct $\mathcal{E}_n^{(p)}$ when $n$ is a prime number greater than $p$.
We prove Theorem~\ref{thm:excep GAPN code}, which is our second main result.
To prove Theorem~\ref{thm:excep GAPN code}(i), we combine Theorem~\ref{thm:GAPN code} with a geometric characterization of $p$-exceptional monomial GAPN functions.
The redundancy bound yields the optimality assertion in
Theorem~\ref{thm:excep GAPN code}(ii)(a).
We also study the dimensions and minimum distances of the two codes.
In Section~\ref{sec:WXF code}, we recall Ding's construction and compare the codes introduced in this paper with the reciprocals of the cyclic codes constructed by Wang, Xiang and Feng from two families of GAPN functions.

\section{Preliminaries}
\label{sec:preliminaries}

\subsection{Nonlinear functions over finite fields}
\label{subsec:nonlinear functions}

Let $p$ be a prime number, let $n$ be a positive integer and put $q \coloneqq p^n$.
Let $\operatorname{Tr}_{q/p}$ and $\operatorname{N}_{q/p}$ denote the trace and the norm of the extension $\mathbb{F}_q/\mathbb{F}_p$, respectively:
\[
\operatorname{Tr}_{q/p}(z)
= \sum_{j=0}^{n-1} z^{p^j}
\quad \mbox{and}
\quad
\operatorname{N}_{q/p}(z)
= \prod_{j=0}^{n-1} z^{p^j}
= z^{(q-1)/(p-1)}
\quad (z \in \mathbb{F}_q).
\]
For any $a \in \mathbb{F}_p$, the equalities  $\operatorname{Tr}_{q/p}(a)=na$ and $\operatorname{N}_{q/p}(a)=a^n$ hold.
The trace pairing
\[
\mathbb{F}_q \times \mathbb{F}_q \longrightarrow \mathbb{F}_p,
\quad
(x,y) \longmapsto \operatorname{Tr}_{q/p}(xy)
\]
is non-degenerate.

For a non-negative integer $r$, write $r=\sum_{s \geq 0} c_s(r)p^s$ for its $p$-adic expansion.
The \emph{$p$-weight} of $r$ is defined by
\[
w_p(r) \coloneqq \sum_{s \geq 0} c_s(r).
\]
Any function $f \colon \mathbb{F}_q \to \mathbb{F}_q$ has a unique polynomial representation
\[
f(x)=\sum_{r=0}^{q-1} a_r x^r,
\quad a_r \in \mathbb{F}_q.
\]
For each non-zero function $f$, its \emph{algebraic degree} is defined by
\[
d^\circ(f)
\coloneqq
\max\Set{ w_p(r) | 0 \leq r \leq q-1,\ a_r \ne 0 }
\]
(see \cite[Definition~2.3]{KT2017}).
For the zero function, define $d^\circ(0) \coloneqq 0$.

\begin{remark} \label{rem:alg deg}
Let $f \colon \mathbb{F}_q\to\mathbb{F}_q$ be a function and let \(\{\beta_0,\ldots,\beta_{n-1}\}\) be an \(\mathbb F_p\)-basis of \(\mathbb F_q\).
\begin{enumerate}[(i)]
\item 
It is well known that the algebraic degree of \(f\) can also be defined in terms of its multivariate polynomial representation (see, for example, \cite[Section~2]{Edel2010}).
There exists a unique polynomial \(\widetilde f\in\mathbb F_q[X_0,\ldots,X_{n-1}]\) of degree at most \(p-1\) in each variable such that
\[
f\left(\sum_{i=0}^{n-1}x_i\beta_i\right)
=\widetilde f(x_0,\ldots,x_{n-1})
\]
for any \(x_0,\ldots,x_{n-1}\in\mathbb F_p\). 
If \(f\) is non-zero, then \(d^\circ(f)\) coincides with the total degree of \(\widetilde f\). In particular, the total degree of \(\widetilde f\) is independent of the choice of the \(\mathbb F_p\)-basis of \(\mathbb F_q\).
Note that if $f(\mathbb{F}_q)\subseteq\mathbb{F}_p$, then
$\widetilde{f}\in\mathbb{F}_p[X_0,\ldots,X_{n-1}]$.

\item 
Write $f(x)=\sum_{j=0}^{n-1}g_j(x)\beta_j$ with
$g_j\colon\mathbb{F}_q\to\mathbb{F}_p$ ($0 \leq j \leq n-1$). 
Then
\[
d^\circ(f)=\max_{0\le j\le n-1}d^\circ(g_j).
\]
\end{enumerate}
\end{remark}

Let $d$ be a positive integer and put $f_d(x)\coloneqq x^d \in \mathbb{F}_p[x]$. 
Let $e$ denote the unique integer with $1 \leq e \leq q-1$ and $e \equiv d \mod (q-1)$. 
Since $f_d=f_e$ on $\mathbb{F}_q$, the equality
$d^\circ(f_d)=w_p(e)$ holds.

\begin{proposition}[{\cite[Proposition~2.2(ii)--(iii)]{KM2026}}]
\label{prop:GAPN condition d}
Let $n \geq 2$ be an integer. 
\begin{enumerate}[(i)]
\item 
If $d^{\circ}(f_d) \leq p-1$, then $f_d$ is not a GAPN function on $\mathbb{F}_{q}$.
\item 
If $\gcd(d,p-1) \ne 1$, then $f_d$ is not a GAPN function on $\mathbb{F}_{q}$.
\end{enumerate}
\end{proposition}

We now define the polynomial $\psi_d$ associated with $d$.
Let $\nu$ be the unique non-negative integer such that $p^\nu \mid d$ and $p^{\nu+1} \nmid d$.
We regard $GD_1 f_d(x)=\sum_{j\in\mathbb{F}_p}(x+j)^d$ as a polynomial in $\mathbb{F}_p[x]$. 
Lemma~3.2(ii) in \cite{KM2026} shows that the quotient in the following definition belongs to $\mathbb{F}_p[x,y]$.

\begin{definition}[{\cite[Definition~3.1(iii)]{KM2026}}]
\label{def:psi}
Put
\[
\psi_d(x,y)
\coloneqq
\frac{GD_1 f_d(x)-GD_1 f_d(y)}
     {\bigl((x-y)^p-(x-y)\bigr)^{p^\nu}}.
\]
\end{definition}

For a fixed extension degree $n$, monomial GAPN functions have the following geometric characterization.
For each subfield $K$ of $\overline{\mathbb{F}_p}$ and each polynomial $h \in K[x,y]$, put
\[
V(h)(K)
\coloneqq
\Set{ (a,b) \in \mathbb{A}^2(K) | h(a,b)=0 }.
\]

\begin{proposition}[{\cite[Proposition~3.4]{KM2026}}]
\label{prop:geom charct GAPN}
The function $f_d$ is a GAPN function on $\mathbb{F}_q$ if and only if 
\(V(\psi_d)(\mathbb{F}_q)
\subseteq
V\bigl((x-y)^p-(x-y)\bigr)(\mathbb{F}_q)\).
\end{proposition}

There is also a geometric characterization of $p$-exceptional monomial GAPN functions.

\begin{proposition}[{\cite[Theorem~1.6]{KM2026}}]
\label{prop:geom charct p-excep GAPN}
The function $f_d$ is a $p$-exceptional monomial GAPN function if and only if
the associated polynomial $\psi_d \in \mathbb{F}_p[x,y]$ is non-zero
and has no absolutely irreducible factor defined over $\mathbb{F}_p$.
\end{proposition}

\subsection{Coding theory}
\label{subsec:coding theory}

Let $p$ be a prime number, let $n \geq 2$ be an integer and put $q \coloneqq p^n$.
Let $I$ be a non-empty finite set. 

\begin{definition}
\begin{enumerate}[(i)]
\item
A \emph{$p$-ary linear code} with coordinate set $I$ is an $\mathbb{F}_p$-linear subspace $C$ of $\mathbb{F}_p^I$.
Its \emph{length} is $|I|$, its \emph{dimension} is $\dim_{\mathbb{F}_p} C$ and its \emph{redundancy} is
\[
\rho(C) \coloneqq |I|-\dim_{\mathbb{F}_p} C.
\]
An element of $C$ is called a \emph{codeword}, and a linear subspace of $C$ is called a \emph{subcode}.

\item
The \emph{support} and \emph{Hamming weight} of a vector $c=(c_i)_{i \in I} \in \mathbb{F}_p^I$ are defined by
\[
\mathrm{supp}(c) \coloneqq \Set{ i \in I | c_i \ne 0 }
\quad \mbox{and} \quad 
\mathrm{wt}(c) \coloneqq |\mathrm{supp}(c)|, 
\]
respectively. 
Let $C$ be a $p$-ary linear code with coordinate set $I$.
The \emph{Hamming distance} between two codewords $c \in C$ and $c' \in C$ is $d_H(c,c') \coloneqq \mathrm{wt}(c-c')$.
The \emph{minimum distance} of $C$ is defined by
\[
d_{\min}(C) \coloneqq
\begin{cases}
\displaystyle\min_{0 \ne c \in C} \mathrm{wt}(c)
  & \text{if } C \ne \{0\},\\
\infty
  & \text{if } C=\{0\}.
\end{cases}
\]
We write $[|I|,\dim_{\mathbb{F}_p} C,d_{\min}(C)]_p$ for the parameters of $C$. 
\end{enumerate}
\end{definition}

\begin{definition}
Let $C$ be a $p$-ary linear code with coordinate set $I$, and put $N \coloneqq |I|$.
\begin{enumerate}[(i)]
\item
Fix an ordering of the coordinates and index them by $0,\ldots,N-1$.
The code $C$ is called a \emph{cyclic code} if it is invariant under the cyclic shift
\[
(c_0,\ldots,c_{N-1})
\longmapsto
(c_{N-1},c_0,\ldots,c_{N-2}).
\]

\item
Consider the bijection
\begin{align*}
\mathbb{F}_p^I
&\longrightarrow \mathbb{F}_p[Z]/(Z^N-1),\\
c=(c_0,c_1,\ldots,c_{N-1})
&\longmapsto
c(Z) \coloneqq c_0+c_1Z+\cdots+c_{N-1}Z^{N-1}
\mod (Z^N-1).
\end{align*}
Under this bijection, a cyclic code $C$ corresponds to an ideal of $\mathbb{F}_p[Z]/(Z^N-1)$.
The unique monic divisor $g(Z)$ of $Z^N-1$ that generates this ideal is called the \emph{generator polynomial} of $C$.
\end{enumerate}
\end{definition}

For any $p$-ary cyclic code $C=(g)$ of length $N$, the equality $\dim_{\mathbb{F}_p} C=N-\deg g$ holds, which implies that $\rho(C)=\deg g$.

\begin{definition}\label{def:syndrome}
Let $C$ be a $p$-ary linear code with coordinate set $I$, and let $W$ be a vector space over $\mathbb{F}_p$.
An $\mathbb{F}_p$-linear map $S \colon \mathbb{F}_p^I \to W$ with $\ker S=C$ is called a \emph{syndrome map} for $C$.
For a received word $y \in \mathbb{F}_p^I$, the vector $S(y)$ is called its \emph{syndrome}.
The matrix of $S$ with respect to the standard basis of $\mathbb{F}_p^I$ and a chosen basis of $W$ is called a \emph{parity-check matrix} for $C$.
In this paper, we allow parity-check matrices with linearly dependent rows.
\end{definition}

With the notation of Definition~\ref{def:syndrome}, the rank--nullity theorem shows that 
\[
\mathrm{rank}\,S
=
\dim_{\mathbb{F}_p}\mathrm{im}\,S
=
|I|-\dim_{\mathbb{F}_p}\ker S
=
|I|-\dim_{\mathbb{F}_p}C
=
\rho(C).
\]

\begin{definition}
Let $C$ be a $p$-ary linear code with coordinate set $I$, and let $\mathcal{E}$ be a subset of $\mathbb{F}_p^I$ containing $0$. 
We say that $C$ \emph{corrects} $\mathcal{E}$ if the map
\[
C \times \mathcal{E} \longrightarrow \mathbb{F}_p^I,
\quad
(c,e) \longmapsto c+e
\]
is injective.
In this case, we call $\mathcal{E}$ a set of \emph{admissible error patterns} for $C$.
\end{definition}

We use the following lemma to prove the statements (a)--(b) of our first main result (Theorem~\ref{thm:GAPN code}) in Section~\ref{sec:main 1} and to give a lower bound on the redundancy of linear codes in Section~\ref{sec:main 2}.

\begin{lemma}[{See \cite[Theorems~4.8.4(v) and~4.8.11(iii)]{LingXing2004}}]
\label{lem:syndrome}
Let $C$ be a $p$-ary linear code with coordinate set $I$ and put $\rho \coloneqq \rho(C)$.
Let $\mathcal{E}$ be a subset of $\mathbb{F}_p^I$ containing $0$, let $W$ be a vector space over $\mathbb{F}_p$ and let $S \colon \mathbb{F}_p^I \to W$ be a syndrome map for $C$.
\begin{enumerate}[(i)]
\item
The following are equivalent:
\begin{enumerate}[(a)]
\item $C$ corrects $\mathcal{E}$;
\item the restriction $S|_{\mathcal{E}} \colon \mathcal{E} \to W$
is injective.
\end{enumerate}

\item
If one of the equivalent conditions in~(i) holds, then $|\mathcal{E}| \leq p^\rho$.
\end{enumerate}
\end{lemma}

We now recall the definition and some basic properties of
generalized Reed--Muller codes.

\begin{definition}
\label{def:Generalized Reed--Muller}
\begin{enumerate}[(i)]
\item
Let $r$ be an integer with $0 \leq r \leq n(p-1)$.
Let $\mathbb{F}_p[X_0,\ldots,X_{n-1}]_r$ denote the set of polynomials in $\mathbb{F}_p[X_0,\ldots,X_{n-1}]$ of total degree at most $r$.
The \emph{generalized Reed--Muller code of order $r$} is
\[
\operatorname{RM}_p(r,n)
\coloneqq
\Set{
  \left( F(x_0,\ldots,x_{n-1}) \right)_{x \in \mathbb{F}_q}
  |
  F \in \mathbb{F}_p[X_0,\ldots,X_{n-1}]_r
}
\subseteq \mathbb{F}_p^{\mathbb{F}_q},
\]
where $\{\beta_0,\ldots,\beta_{n-1}\}$ is a fixed $\mathbb{F}_p$-basis of $\mathbb{F}_q$ and
$x=\sum_{i=0}^{n-1}x_i\beta_i$ with $x_i\in\mathbb{F}_p$.

\item
Let $R_n^{(p)}$ denote the generalized Reed--Muller code of order $(n-1)(p-1)-1$: 
\[
R_n^{(p)}
=
\operatorname{RM}_p\bigl((n-1)(p-1)-1,n\bigr).
\]
\end{enumerate}
\end{definition}

Note that $\operatorname{RM}_p(r,n)$ is independent of the choice of the $\mathbb{F}_p$-basis of $\mathbb{F}_q$ (see also Remark~\ref{rem:alg deg}(i)).

For each $p$-ary linear code $C$ with coordinate set $I$,
the \emph{dual code} of $C$ is defined by
\[
C^\perp
\coloneqq
\Set{
  y \in \mathbb{F}_p^I
  |
  \sum_{i \in I} c_i y_i = 0
  \text{ for any } c \in C
}.
\]

\begin{lemma}\label{lem:Reed-Muller}
The following hold: 
\begin{gather*}
(R_n^{(p)})^\perp=\operatorname{RM}_p(p-1,n), 
\quad 
\dim_{\mathbb{F}_p} R_n^{(p)}
=
q-\binom{n+p-1}{p-1},
\quad
\rho(R_n^{(p)})
=
\binom{n+p-1}{p-1}
\\
\mbox{and} 
\quad
d_{\min}(R_n^{(p)})=2p.
\end{gather*}
\end{lemma}

\begin{proof}
Theorem~2.2.1 in \cite{DGMW1970} shows the first equality in Lemma~\ref{lem:Reed-Muller}. 
Thus, Lemma~2.4.7 in \cite{DGMW1970} shows that 
\begin{align*}
\rho(R_n^{(p)})
&=
\dim_{\mathbb{F}_p}\mathrm{RM}_p(p-1,n)
=
\#\Set{
  (e_1,\ldots,e_n) \in \mathbb{Z}_{\geq 0}^n
  |
  \sum_{i=1}^n e_i \leq p-1
}
\\
&=
\binom{n+p-1}{p-1}.
\end{align*}
The second equality in Lemma~\ref{lem:Reed-Muller} holds since $R_n^{(p)}$ has length $|\mathbb{F}_q| = q$.
Theorem~2.6.2 in \cite{DGMW1970} gives the last equality in Lemma~\ref{lem:Reed-Muller} since $(n-1)(p-1)-1=(n-2)(p-1)+(p-2)$.
\end{proof}

\begin{lemma}\label{lem:RM degree criterion}
\begin{enumerate}[(i)]
\item
Let $H\colon\mathbb{F}_q\to\mathbb{F}_q$ be a function.
Then $d^\circ(H)\leq p-1$ if and only if \(\sum_{x\in\mathbb{F}_q} c_x H(x)=0\) for any \(c\in R_n^{(p)}\). 

\item
Let $c=(c_x)_{x\in\mathbb{F}_q} \in \mathbb{F}_p^{\mathbb{F}_q}$.
Then $c\in R_n^{(p)}$ if and only if \(\sum_{x\in\mathbb{F}_q} c_x H(x)=0\) for any function $H\colon\mathbb{F}_q\to\mathbb{F}_p$ with $d^{\circ}(H) \leq p-1$.
\end{enumerate}
\end{lemma}

\begin{proof}
Remark~\ref{rem:alg deg}, Definition~\ref{def:Generalized Reed--Muller}(i) and Lemma~\ref{lem:Reed-Muller} show that 
\[
(R_n^{(p)})^\perp
=\operatorname{RM}_p(p-1,n)
=\Set{
	(F(x))_{x\in\mathbb{F}_q}
	|
	F \colon \mathbb{F}_q \to \mathbb{F}_p, \ 
	d^\circ(F)\le p-1
}.
\]
\begin{enumerate}[(i)]
\item 
Let $\{\beta_0,\ldots,\beta_{n-1}\}$ be an $\mathbb{F}_p$-basis of $\mathbb{F}_q$.
Write \(H(x)=\sum_{j=0}^{n-1}h_j(x)\beta_j\) with \(h_j \colon \mathbb{F}_q \to \mathbb{F}_p\) (\(0\leq j\leq n-1\)).
Remark~\ref{rem:alg deg}(ii) shows that \(d^\circ(H)\le p-1\) if and only if \(d^\circ(h_j)\le p-1\) for any \(0\le j\le n-1\). 
The latter is equivalent to the relation  \((h_j(x))_{x\in\mathbb F_q}\in(R_n^{(p)})^\perp\) for any \(0\le j\le n-1\). 
Since the equalities 
\[
\sum_{x\in\mathbb{F}_q}c_xH(x)
= \sum_{x\in\mathbb{F}_q}c_x \sum_{j=0}^{n-1}h_j(x)\beta_j
=\sum_{j=0}^{n-1}
\left(\sum_{x\in\mathbb F_q}c_xh_j(x)\right)\beta_j
\]
hold for any $c \in \mathbb{F}_p^{\mathbb{F}_q}$, the desired equivalence holds.

\item 
Since \(R_n^{(p)}=((R_n^{(p)})^\perp)^\perp\), 
the desired equivalence holds.
\qedhere 
\end{enumerate}
\end{proof}

Fix a primitive element $\alpha$ of $\mathbb{F}_q$ and order the coordinates indexed by $\mathbb{F}_q^\times$ as $\alpha^0$, $\alpha^1$, $\ldots$, $\alpha^{q-2}$. 
Let $\pi_0$ denote the puncturing map that deletes the coordinate indexed by $0$:
\[
\pi_0 \colon \mathbb{F}_p^{\mathbb{F}_q} \longrightarrow \mathbb{F}_p^{\mathbb{F}_q^{\times}},
\quad
(c_x)_{x \in \mathbb{F}_q} \longmapsto (c_x)_{x \in \mathbb{F}_q^{\times}}.
\]
For each $\mathbb{F}_p$-affine permutation $P$ of $\mathbb{F}_q$, let $\Pi_P$ denote the induced coordinate permutation on $\mathbb{F}_p^{\mathbb{F}_q}$, given by
\[
(\Pi_P c)_x \coloneqq c_{P^{-1}(x)}
\qquad
\bigl(x \in \mathbb{F}_q,\ c \in \mathbb{F}_p^{\mathbb{F}_q}\bigr).
\]

\begin{lemma}
\label{lem:RM affine invariant}
Let $P$ be an $\mathbb{F}_p$-affine permutation of $\mathbb{F}_q$. 
\begin{enumerate}[(i)]
\item
The code $R_n^{(p)}$ is invariant under $\Pi_P$. 

\item
Assume that $P(0)=0$. 
Then the punctured code $\pi_0(R_n^{(p)})$ is invariant under the coordinate permutation induced by the restriction of $P$ to $\mathbb{F}_q^\times$.
In particular, $\pi_0(R_n^{(p)})$ is cyclic.
\end{enumerate}
\end{lemma}

\begin{proof}
\begin{enumerate}[(i)]
\item
Definition~\ref{def:Generalized Reed--Muller} shows that any codeword $c \in R_n^{(p)}$ has the form $(F(x))_{x\in\mathbb{F}_q}$ for some polynomial $F$ of total degree at most $(n-1)(p-1)-1$.
Then for any $x \in \mathbb{F}_q$, the equalities 
\[
\left( \Pi_P c \right)_{x} 
= c_{P^{-1}(x)} 
= F (P^{-1}(x))
= \left( F \circ P^{-1} \right) (x)
\]
hold. 
Since $P^{-1}$ is affine, $F\circ P^{-1}$ has total degree at most $(n-1)(p-1)-1$. 
Thus, the assertion holds.

\item
Since $P(0) = 0$, the statement (i) in Lemma~\ref{lem:RM affine invariant} implies that for any $c \in R_n^{(p)}$, the relations  
\[
\pi_0(\Pi_P c)
= \bigl(c_{P^{-1}(x)}\bigr)_{x\in\mathbb{F}_q^\times}
\in \pi_0 \left( R_n^{(p)} \right)
\]
hold. 
Thus, the desired invariance holds.

Let $M_{\alpha} \colon \mathbb{F}_q \to \mathbb{F}_q$, $x \mapsto \alpha x$. 
Then for any $c \in R_n^{(p)}$, the equalities 
\[
\pi_0 \left( \Pi_{M_{\alpha}} c \right) 
= \left( c_{M_\alpha^{-1} (x)} \right)_{x \in \mathbb{F}_q^{\times}} 
= \left( c_{\alpha^{-1} x} \right)_{x \in \mathbb{F}_q^{\times}} 
\]
hold. 
Thus, $\Pi_{M_{\alpha}}$ induces the cyclic shift on $\mathbb{F}_p^{\mathbb{F}_q^{\times}}$. 
Therefore, $\pi_0(R_n^{(p)})$ is cyclic.
\qedhere
\end{enumerate}
\end{proof}

We use the following lemma to compare codes by puncturing in Sections~\ref{sec:main 1} and~\ref{sec:WXF code}.

\begin{lemma}
\label{lem:RM orthogonality}
For any $c=(c_x)_{x \in \mathbb{F}_q} \in R_n^{(p)}$, the following hold:
\begin{enumerate}[(i)]
\item
\(\sum_{x \in \mathbb{F}_q} c_x=0\);

\item
if $1 \leq e < q-1$ and $w_p(e) \leq p-1$, then
\(
\sum_{x \in \mathbb{F}_q^{\times}} c_x x^e=0
\);

\item
for any function $f \colon \mathbb{F}_q \to \mathbb{F}_q$, the equality 
\(
\sum_{x \in \mathbb{F}_q^{\times}} c_x\bigl(f(x)-f(0)\bigr)
=
\sum_{x \in \mathbb{F}_q} c_x f(x)
\) holds.
\end{enumerate}
\end{lemma}

\begin{proof}
\begin{enumerate}[(i)]
\item
Since the constant function $1$ has algebraic degree zero,
Lemma~\ref{lem:RM degree criterion}(i) shows that 
\(\sum_{x\in\mathbb{F}_q} c_x=0\).

\item
Assume that $1\leq e<q-1$ and $w_p(e)\leq p-1$.
Since $d^\circ(f_e)=w_p(e)\leq p-1$, 
Lemma~\ref{lem:RM degree criterion}(i) shows that 
\(\sum_{x\in\mathbb{F}_q^{\times}} c_x x^e = \sum_{x\in\mathbb{F}_q} c_x x^e=0\).

\item 
The equality (i) in Lemma~\ref{lem:RM orthogonality} shows that 
\begin{align*}
\sum_{x \in \mathbb{F}_q^{\times}} c_x\bigl(f(x)-f(0)\bigr)
&=
\sum_{x \in \mathbb{F}_q} c_x\bigl(f(x)-f(0)\bigr)
=
\sum_{x \in \mathbb{F}_q} c_x f(x)
-f(0)\sum_{x \in \mathbb{F}_q} c_x
\\
&=
\sum_{x \in \mathbb{F}_q} c_x f(x).
\end{align*}
\qedhere
\end{enumerate}
\end{proof}

For each $a \in \mathbb{F}_q^\times$ and each $b \in \mathbb{F}_q$, the set $L=b+a\mathbb{F}_p$ is called an \emph{affine $\mathbb{F}_p$-line}, and the subspace $a\mathbb{F}_p$ is called its \emph{direction}.
Two affine $\mathbb{F}_p$-lines are called \emph{parallel} if they have the same direction.

We use the following characterization of the minimum-weight codewords of $R_n^{(p)}$ to prove the statement (c) of our first main result (Theorem~\ref{thm:GAPN code}) in Section~\ref{sec:main 1}
and to give a lower bound on the codimension of certain
subcodes of $R_n^{(p)}$ in Section~\ref{sec:main 2}.

\begin{lemma}
\label{lem:rmwords}
For any non-zero vector $c \in \mathbb{F}_p^{\mathbb{F}_q}$, the following are equivalent:
\begin{enumerate}[(i)]
\item $c \in R_n^{(p)}$ and $\mathrm{wt}(c)=2p$;

\item there exist $\lambda \in \mathbb{F}_p^\times$ and two distinct parallel affine $\mathbb{F}_p$-lines $L_1$ and $L_2$ such that
\[
c=\lambda\left( \mathbf{1}_{L_1}-\mathbf{1}_{L_2} \right).
\]
\end{enumerate}
\end{lemma}

\begin{proof}
Let us show that the statement (i) implies the statement (ii). 
Assume that the statement (i) holds. 
Lemma~\ref{lem:Reed-Muller} shows that $c$ is a minimum-weight codeword of $R_n^{(p)}$. 
Theorem~1 in \cite{Leducq2012} with $t=n-2$ and $s=p-2$ shows that there exist an element $b\in\mathbb{F}_q$ and an $\mathbb{F}_p$-basis $\{\beta_0,\ldots,\beta_{n-1}\}$ of $\mathbb{F}_q$ such that 
\begin{align*}
x &= b+\sum_{i=0}^{n-1} x_i\beta_i \quad (x \in \mathbb{F}_q, \ x_i \in \mathbb{F}_p) \quad \mbox{and} 
\\
c &= \left( F(x_0, \dots, x_{n-1}) \right)_{x \in \mathbb{F}_q} , \quad 
F(x_0, \dots, x_{n-1}) \coloneqq \mu \prod_{i=0}^{n-3} \left( 1-x_i^{p-1} \right) \prod_{j=1}^{p-2} \left( x_{n-2}-\gamma_j \right),
\end{align*}
where $\mu \in \mathbb{F}_p^\times$ and $\gamma_1$, $\ldots$, $\gamma_{p-2}$ are distinct elements of $\mathbb{F}_p$.
Let $u_1$ and $u_2$ be the two elements of $\mathbb{F}_p\setminus\{\gamma_1,\ldots,\gamma_{p-2}\}$, and put
\begin{align*}
L_j &\coloneqq (b+u_j\beta_{n-2})+\beta_{n-1}\mathbb{F}_p
= \Set{x \in \mathbb{F}_q |
     x_i=0 \ (0\leq i\leq n-3),\ x_{n-2}=u_j}
\end{align*}
for each $j \in \{1, 2\}$. 
The lines $L_1$ and $L_2$ have the same direction $\beta_{n-1}\mathbb{F}_p$ and are distinct since $(u_2-u_1)\beta_{n-2}\notin\beta_{n-1}\mathbb{F}_p$.
Put $g(T)\coloneqq\prod_{j=1}^{p-2}(T-\gamma_j)$. 
Then $T^p - T = (T - u_1) (T - u_2) g(T)$ and 
\begin{align*}
-1 
= \left. \dfrac{d}{dT} (T^p - T) \right|_{T=u_j} 
= \left. \dfrac{d}{dT} ((T - u_1) (T - u_2) g(T)) \right|_{T=u_j} 
= (-1)^j (u_2 - u_1) g(u_j)
\end{align*}
for any $j \in \{1,2\}$. 
Thus, the equalities 
\[
g(u_1) = \dfrac{1}{u_2 - u_1} = - g(u_2)
\]
hold. 
Put $\lambda\coloneqq\mu/(u_2-u_1)$. 
Then the following equality holds: 
\[
F(x_0, \dots, x_{n-1}) = 
\begin{cases}
0 & \text{if } x \in \mathbb{F}_q \setminus (L_1 \sqcup L_2), \\
\lambda & \text{if } x \in L_1, \\
-\lambda & \text{if } x \in L_2, \\
\end{cases}
\]
which implies that $c=\lambda (\mathbf{1}_{L_1}-\mathbf{1}_{L_2})$. 

Let us show that the statement (ii) implies the statement (i). 
Assume that the statement (ii) holds. 
Since $L_1$ and $L_2$ are disjoint and each contains $p$ points, the equality $\mathrm{wt}(c)=2p$ holds. 
Let us show that $c\in R_n^{(p)}$. 
Let $H\colon\mathbb{F}_q\to\mathbb{F}_p$ be a function with $d^\circ(H)\leq p-1$. 
To complete the proof, it suffices to show that
\(
\sum_{x\in\mathbb{F}_q} c_x H(x)=0
\) (see Lemma~\ref{lem:RM degree criterion}(ii)). 
Write $L_1=b_1+a\mathbb{F}_p$ and $L_2=b_2+a\mathbb{F}_p$, where \(a\in\mathbb F_q^\times\), \(b_1 \in \mathbb{F}_q\) and \(b_2\in\mathbb F_q\). 
Since $\{a,a\alpha,\dots,a\alpha^{n-1}\}$ is an
$\mathbb{F}_p$-basis of $\mathbb{F}_q$, Remark~\ref{rem:alg deg}(i) shows that there exists a polynomial $\widetilde{H} \in \mathbb{F}_p[X_0, \dots, X_{n-1}]$ of total degree at most $p-1$ such that 
\[
H \left( \sum_{i=0}^{n-1} x_i a\alpha^i \right) 
= \widetilde{H}(x_0, \dots, x_{n-1})
\]
for any \(x_0,\ldots,x_{n-1}\in\mathbb F_p\).
For each $j \in \{1,2\}$, put
\[
G_j(T)\coloneqq
\widetilde{H}(b_{j,0}+T,b_{j,1},\ldots,b_{j,n-1}),
\]
where $b_j = \sum_{i=0}^{n-1}b_{j,i} a\alpha^i$ with $b_{j,i} \in \mathbb{F}_p$.
Since \(\widetilde H\) has total degree at most \(p-1\), the coefficient of \(T^{p-1}\) in \(G_j(T)\) coincides with the coefficient of \(X_0^{p-1}\) in \(\widetilde H\) for any \(j\in\{1,2\}\). 
Thus, \(G_1(T)-G_2(T)\) has degree at most \(p-2\).
Since the sum over \(\mathbb F_p\) of any polynomial of degree at most \(p-2\) is zero, the following equalities hold:
\[
\begin{aligned}
\sum_{x\in\mathbb F_q}c_xH(x)
&=\lambda\sum_{t\in\mathbb F_p}
\bigl(H(b_1+ta)-H(b_2+ta)\bigr)
=\lambda\sum_{t\in\mathbb F_p}
\bigl(G_1(t)-G_2(t)\bigr)=0.
\end{aligned}
\]
\end{proof}

We use the following elementary lemma from linear algebra
to study the cyclicity and equality of codes in
Section~\ref{sec:main 1}.

\begin{lemma}
\label{lem:linear factorization}
Let $K$ be a field, and let $V$, $W_1$ and $W_2$ be finite-dimensional vector spaces over $K$.
For any $K$-linear maps $\varphi_1 \colon V \to W_1$ and $\varphi_2 \colon V \to W_2$, the following are equivalent:
\begin{enumerate}[(i)]
\item $\ker\varphi_1 \subseteq \ker\varphi_2$;

\item there exists a $K$-linear map $\psi \colon W_1 \to W_2$ such that $\varphi_2=\psi \circ \varphi_1$.
\end{enumerate}
Assume that $\ker\varphi_1=\ker\varphi_2$. 
Then $\mathrm{im}\,\varphi_1$ and $\mathrm{im}\,\varphi_2$ are naturally isomorphic. 
In addition, assume that $\dim_K W_1 = \dim_K W_2$. 
Then $\psi$ can be chosen to be a $K$-linear isomorphism.
\end{lemma}

\begin{proof}
Put $d \coloneqq \dim_{K} W_1$ and $e \coloneqq \dim_{K} \mathrm{im}\,\varphi_1$, and let $\{v_1, \dots, v_{d}\}$ be a basis of $W_1$ such that $\{v_1, \dots, v_{e}\}$ is a basis of $\mathrm{im}\,\varphi_1$. 

The statement (ii) immediately implies the statement (i).
Let us show the converse. 
Assume that the statement (i) holds. 
Then the map
\[
\psi_0 \colon \mathrm{im}\,\varphi_1 \longrightarrow \mathrm{im}\,\varphi_2,
\quad
\varphi_1(v) \longmapsto \varphi_2(v)
\]
is well-defined, $K$-linear and surjective.
If $e = d$, then $\mathrm{im}\,\varphi_1 = W_1$, which implies that $\psi \coloneqq \psi_0$ satisfies the desired properties. 
If $e < d$, then we define the $K$-linear map $\psi \colon W_1 \to W_2$ by 
\[
\psi (v_j) \coloneqq 
\begin{cases}
\psi_0 (v_j) & (1 \leq j \leq e), \\
0 & (e + 1 \leq j \leq d). 
\end{cases}
\]
Then the equality $\varphi_2=\psi \circ \varphi_1$ holds. 
Thus, the statement (ii) holds.

Assume that $\ker\varphi_1=\ker\varphi_2$. 
Then $\psi_0$ is also injective, which implies that $\psi_0$ is a $K$-linear isomorphism.
Assume that $\dim_K W_1 = \dim_K W_2$. 
If $e = d$, then $\psi \coloneqq \psi_0$ is a $K$-linear isomorphism satisfying $\varphi_2=\psi \circ \varphi_1$. 
Assume that $e < d$. 
Then $\{ \psi_0(v_1), \dots, \psi_0(v_e) \}$ is a basis of $\mathrm{im}\, \varphi_2 \subsetneq W_2$. 
Let $\{ \psi_0(v_1), \dots, \psi_0(v_e), u_1, \dots, u_{d-e} \}$ be a basis of $W_2$. 
Then we may instead choose $\psi$ to be the $K$-linear isomorphism defined by  
\[
\psi (v_j) \coloneqq 
\begin{cases}
\psi_0 (v_j) & (1 \leq j \leq e), \\
u_{j-e} & (e + 1 \leq j \leq d). 
\end{cases}
\]
Then the equality $\varphi_2=\psi \circ \varphi_1$ holds. 
\end{proof}

\section{Two linear codes associated with a function}
\label{sec:main 1}

Throughout this section, let $p$ be a prime number, let $n \geq 2$ be an integer and put $q \coloneqq p^n$.
Let $f \colon \mathbb{F}_q \to \mathbb{F}_q$ be a function.
For a positive integer $d$, put $f_d(x) \coloneqq x^d \in \mathbb{F}_p[x]$.

\subsection{Error correction, minimum distance and the GAPN property}
\label{subsec:proof 1}

To prove our first main result (Theorem~\ref{thm:GAPN code}), we use the following observation.
The function $f$ is a GAPN function on $\mathbb{F}_q$ if and only if the sums of $f$ over any two distinct parallel affine $\mathbb{F}_p$-lines are different.

To characterize the GAPN property of $f$, we first consider the error-correcting capability of $E_{f,n}^{(p)}$.

\begin{definition}
\label{def:GAPN code}
\begin{enumerate}[(i)]
\item
Put
\begin{align*}
E^{(p)}_{f,n}
&\coloneqq
\Set{
  c=(c_x)_{x \in \mathbb{F}_q^\times} \in \mathbb{F}_p^{\mathbb{F}_q^\times}
  |
  \sum_{x \in \mathbb{F}_q^\times} c_x x^{p-1}
  =
  \sum_{x \in \mathbb{F}_q^\times} c_x \bigl(f(x)-f(0)\bigr)
  =0
} \quad \mbox{and}\\
E^{(p)}_{d,n}
&\coloneqq E^{(p)}_{f_d,n}
=
\Set{
  c=(c_x)_{x \in \mathbb{F}_q^\times} \in \mathbb{F}_p^{\mathbb{F}_q^\times}
  |
  \sum_{x \in \mathbb{F}_q^\times} c_x x^{p-1}
  =
  \sum_{x \in \mathbb{F}_q^\times} c_x x^d
  =0
}.
\end{align*}

\item
Define the $\mathbb{F}_p$-linear map
\[
S^{(p)}_{f,n} \colon \mathbb{F}_p^{\mathbb{F}_q^\times}
\longrightarrow \mathbb{F}_q \times \mathbb{F}_q,
\quad
c \longmapsto \bigl(S_{p-1}(c),S_f(c)\bigr). 
\]
For each $c=(c_x)_{x \in \mathbb{F}_q^\times}$, put 
\[
S_{p-1}(c) \coloneqq \sum_{x \in \mathbb{F}_q^\times} c_x x^{p-1}
\quad
\mbox{and}
\quad
S_f(c) \coloneqq \sum_{x \in \mathbb{F}_q^\times} c_x \bigl(f(x)-f(0)\bigr).
\]
\end{enumerate}
\end{definition}

\begin{lemma}\label{lem:redundancybound}
The code $E^{(p)}_{f,n}$ is a $p$-ary linear code of length $q-1$, and $S^{(p)}_{f,n}$ is a syndrome map for $E^{(p)}_{f,n}$.
Moreover, the redundancy of $E^{(p)}_{f,n}$ is at most $2n$.
\end{lemma}

\begin{proof}
Definition~\ref{def:GAPN code} shows that $\ker S^{(p)}_{f,n}=E^{(p)}_{f,n}$. 
Thus, $E^{(p)}_{f,n}$ is a $p$-ary linear code of length $q-1$ and $S^{(p)}_{f,n}$ is a syndrome map for it. 
The redundancy of $E^{(p)}_{f,n}$ is the rank of $S^{(p)}_{f,n}$, which is at most $\dim_{\mathbb{F}_p}(\mathbb{F}_q \times \mathbb{F}_q)=2n$.
\end{proof}

\begin{example}
\label{ex:E2}
Let $p=2$, let $n>3$ and let $d$ be an odd integer with $3 \leq d < q-1$.
Then
\[
E_{d,n}^{(2)}
=
\Set{
  c=(c_x)_{x \in \mathbb{F}_q^\times} \in \mathbb{F}_2^{\mathbb{F}_q^\times}
  |
  \sum_{x \in \mathbb{F}_q^\times} c_x x
  =
  \sum_{x \in \mathbb{F}_q^\times} c_x x^d
  =0
}
=
C^{(2)}_{d,n}.
\]
\end{example}

\begin{definition}
\label{def:line}
For each $\lambda \in \mathbb{F}_p^\times$ and each affine $\mathbb{F}_p$-line $L$, put
\[
e_{\lambda,L}
\coloneqq
\lambda \mathbf{1}_{L\setminus\{0\}}
\in \mathbb{F}_p^{\mathbb{F}_q^\times}.
\]
The set of error patterns $\mathcal{E}^{(p)}_n$ is defined by 
\[
\mathcal{E}^{(p)}_n
\coloneqq
\{0\} \sqcup
\Set{
  e_{\lambda,L}
  |
  \lambda \in \mathbb{F}_p^\times,\ 
  L \text{ is an affine $\mathbb{F}_p$-line}
}.
\]
\end{definition}

\begin{example}
\label{ex:err2}
Assume that $p=2$. 
Any affine $\mathbb{F}_2$-line has the form $L=b+a\mathbb{F}_2=\{b,b+a\}$ for some $a \in \mathbb{F}_q^\times$ and some $b \in \mathbb{F}_q$.
Thus, the following equalities hold: 
\[
\mathcal{E}^{(2)}_n
=
\{0\} \sqcup
\Set{
  \mathbf{1}_{\{u,v\}\setminus\{0\}} \in \mathbb{F}_2^{\mathbb{F}_q^\times}
  |
  u,v \in \mathbb{F}_q,\ u \ne v
}
=
\mathcal{H}_{n,2}^{(2),\times}.
\]
\end{example}

We use the following lemma to relate the GAPN property of $f$ to the ability of $E^{(p)}_{f,n}$ to correct $\mathcal{E}^{(p)}_n$.

\begin{lemma}
\label{lem:syndrome E}
Let $\lambda \in \mathbb{F}_p^\times$, and let $L=b+a\mathbb{F}_p$, where $a \in \mathbb{F}_q^\times$ and $b \in \mathbb{F}_q$.
Then
\[
S^{(p)}_{f,n}(e_{\lambda,L})
=
\bigl(S_{p-1}(e_{\lambda,L}),S_f(e_{\lambda,L})\bigr)
=
\bigl(-\lambda a^{p-1},\,\lambda GD_a f(b)\bigr).
\]
\end{lemma}

\begin{proof}
For any $x \in \mathbb{F}_q^\times$, the equality 
\[
(e_{\lambda,L})_x
= \begin{cases}
\lambda & \text{if } x \in L, \\
0 & \text{if } x \not \in L\\
\end{cases}
\]
holds. 
Since $L=b+a\mathbb{F}_p=\{b+ja \mid j \in \mathbb{F}_p\}$, the following equalities hold: 
\begin{align*}
S_{p-1}(e_{\lambda,L})
&=
\lambda \sum_{j \in \mathbb{F}_p} (b+ja)^{p-1}
=
\lambda \sum_{k=0}^{p-1}
\binom{p-1}{k} b^{p-1-k}a^k
\sum_{j \in \mathbb{F}_p} j^k
=
-\lambda a^{p-1} \quad \mbox{and} 
\\
S_f(e_{\lambda,L})
&=
\lambda \sum_{j \in \mathbb{F}_p}
\bigl(f(b+ja)-f(0)\bigr)
=
\lambda GD_a f(b).
\end{align*}
\end{proof}

To characterize the GAPN property of $f$, we now consider
the minimum distance of $B_{f,n}^{(p)}$.

\begin{definition} 
\label{def:B}
\begin{enumerate}[(i)]
\item
Define the $\mathbb{F}_p$-linear map
\[
T_f \colon \mathbb{F}_p^{\mathbb{F}_q} \longrightarrow \mathbb{F}_q,
\quad
(c_x)_{x \in \mathbb{F}_q}
\longmapsto
\sum_{x \in \mathbb{F}_q} c_x f(x).
\]

\item
Put \(B^{(p)}_{f,n} \coloneqq \ker T_f \cap R_n^{(p)}\) and \(B^{(p)}_{d,n} \coloneqq B^{(p)}_{f_d,n}\).
\end{enumerate}
\end{definition}

The following lemma gives the dimension of $B^{(p)}_{f,n}$ and bounds on its redundancy and minimum distance.
Recall that $d_{\min}(\{0\})=\infty$.

\begin{lemma}\label{lem:parameter B}
The code $B^{(p)}_{f,n}$ is a subcode of the generalized Reed--Muller code $R^{(p)}_n$, and the following hold: 
\begin{gather*}
\dim_{\mathbb{F}_p} B_{f,n}^{(p)}
=
q-\binom{n+p-1}{p-1}-\operatorname{rank} \left( T_f |_{R_n^{(p)}} \right) ,
\\
\binom{n+p-1}{p-1}
\leq \rho(B_{f,n}^{(p)})
\leq \binom{n+p-1}{p-1}+n
\quad \mbox{and} \quad 
d_{\min}(B_{f,n}^{(p)})
\geq 2p.
\end{gather*}
\end{lemma}

\begin{proof}
Since $B_{f,n}^{(p)}=\ker T_f \cap R_n^{(p)}$, the code $B^{(p)}_{f,n}$ is a subcode of $R^{(p)}_n$. 
The rank--nullity theorem shows that 
\[
\dim_{\mathbb{F}_p} B_{f,n}^{(p)}
=
\dim_{\mathbb{F}_p} R_n^{(p)}-\operatorname{rank} \left( T_f|_{R_n^{(p)}} \right).
\]
Lemma~\ref{lem:Reed-Muller} and the inequalities $0 \leq \operatorname{rank} (T_f|_{R_n^{(p)}}) \leq n$ show the equality for the dimension of $B_{f,n}^{(p)}$ and the inequalities for the redundancy of $B_{f,n}^{(p)}$. 
Since $B_{f,n}^{(p)}$ is a subcode of $R_n^{(p)}$, Lemma~\ref{lem:Reed-Muller} shows the inequality for the minimum distance of $B_{f,n}^{(p)}$. 
\end{proof}

We now restate and prove Theorem~\ref{thm:GAPN code}, which is our first main result. 

\begin{theorem}
\label{thm:equiv}
Let $p$ be a prime number, let $n \geq 2$ be an integer and put $q \coloneqq p^n$.
For a function $f \colon \mathbb{F}_q \to \mathbb{F}_q$, consider the following three conditions:
\begin{enumerate}[(i)]
\item $f$ is a GAPN function on $\mathbb{F}_q$;
\item $E^{(p)}_{f,n}$ corrects $\mathcal{E}^{(p)}_n$;
\item $d_{\min}(B^{(p)}_{f,n})>2p$.
\end{enumerate}
Then the following hold:
\begin{enumerate}[(a)]
\item if $\gcd(n,p-1)=1$, then the condition (i) implies the condition (ii);
\item the condition (ii) implies the condition (i);
\item the conditions (i) and (iii) are equivalent.
\end{enumerate}
\end{theorem}

\begin{proof}
\begin{enumerate}[(a)]
\item
Assume that $f$ is a GAPN function on $\mathbb{F}_q$ and that $\gcd(n,p-1)=1$. 
To prove the condition (ii), it suffices to show that $S^{(p)}_{f,n}$ is injective on $\mathcal{E}^{(p)}_n$ (see Lemma~\ref{lem:syndrome}(i)). 
Lemma~\ref{lem:syndrome E} shows that $(S^{(p)}_{f,n} |_{\mathcal{E}^{(p)}_n})^{-1} (\{ (0,0) \}) = \{ 0\}$. 
Let $e_{\lambda_1,L_1} \in \mathcal{E}^{(p)}_n$ and $e_{\lambda_2,L_2} \in \mathcal{E}^{(p)}_n$ with $S^{(p)}_{f,n} (e_{\lambda_1,L_1}) = S^{(p)}_{f,n} (e_{\lambda_2,L_2})$. 
For each $i \in \{1,2\}$, write $L_i=b_i+a_i\mathbb{F}_p$,
where $a_i \in \mathbb{F}_q^\times$ and $b_i \in \mathbb{F}_q$.
Then Lemma~\ref{lem:syndrome E} shows that 
\[
\lambda_1 a_1^{p-1}=\lambda_2 a_2^{p-1}
\quad \mbox{and} \quad 
\lambda_1 GD_{a_1}f(b_1)=\lambda_2 GD_{a_2}f(b_2).
\]
Since $\operatorname{N}_{q/p}(\lambda_i)=\lambda_i^n$ and $\operatorname{N}_{q/p}(a_i)^{p-1}=1$ for any  $i \in \{1,2\}$, the equalities 
\[
\lambda_1^n 
= \operatorname{N}_{q/p} \left( \lambda_1 a_1^{p-1}\right) 
= \operatorname{N}_{q/p} \left( \lambda_2 a_2^{p-1}\right) 
= \lambda_2^n
\]
hold. 
Thus, the equality $\lambda_1 = \lambda_2$ holds since $\gcd(n,p-1)=1$. 
Then the equality $a_1^{p-1} = a_2^{p-1}$ holds, which implies that $a_1 / a_2 \in \mathbb{F}_p$. 
Thus, the equalities 
\[
a_1\mathbb{F}_p=a_2\mathbb{F}_p 
\quad \mbox{and} \quad 
GD_{a_1}f(b_1)=GD_{a_2}f(b_2)=GD_{a_1}f(b_2)
\]
hold. 
Since $f$ is a GAPN function on $\mathbb{F}_q$, the relation $b_1-b_2 \in a_1\mathbb{F}_p$ holds. 
Therefore, the equalities $\lambda_1 = \lambda_2$ and $L_1=L_2$ hold, which implies that $e_{\lambda_1,L_1}=e_{\lambda_2,L_2}$.

\item
Assume that $E^{(p)}_{f,n}$ corrects $\mathcal{E}^{(p)}_n$.
Lemma~\ref{lem:syndrome}(i) shows that the restriction of $S^{(p)}_{f,n}$ to $\mathcal{E}^{(p)}_n$ is injective.
Assume that $f$ is not a GAPN function on $\mathbb{F}_q$. 
Then there exist $a \in \mathbb{F}_q^\times$, $b_1 \in \mathbb{F}_q$ and $b_2 \in \mathbb{F}_q$ such that \(b_1-b_2 \notin a\mathbb{F}_p\) and \(GD_a f(b_1)=GD_a f(b_2)\).
Put $L_i \coloneqq b_i+a\mathbb{F}_p$ for each $i \in \{1,2\}$. 
Then $L_1$ and $L_2$ are distinct parallel affine $\mathbb{F}_p$-lines. 
Thus, the inequality $e_{1,L_1} \ne e_{1,L_2}$ holds. 
Lemma~\ref{lem:syndrome E} shows that \(S^{(p)}_{f,n}(e_{1,L_1})=S^{(p)}_{f,n}(e_{1,L_2})\). 
This contradicts the injectivity of $S^{(p)}_{f,n} |_{\mathcal{E}^{(p)}_n}$.

\item
Let us prove that the condition~(i) fails if and only if the condition~(iii) fails. 
The condition (i) fails if and only if 
\begingroup
\makeatletter
\renewcommand{\p@enumii}{}
\makeatother
\begin{enumerate}[(A)]
\item \label{statement:1}
the relations \(b_1 - b_2 \not \in a \mathbb{F}_p\) and \(GD_a f(b_1) = GD_a f(b_2)\) hold for some \(a \in \mathbb{F}_q^{\times}\), some \(b_1 \in \mathbb{F}_q\) and some \(b_2 \in \mathbb{F}_q\). 
\end{enumerate}
Since for any \(a \in \mathbb{F}_q^{\times}\), any \(b_1 \in \mathbb{F}_q\) and any \(b_2 \in \mathbb{F}_q\), the equalities 
\begin{align*}
T_f \left( \mathbf{1}_{b_1 + a \mathbb{F}_p}-\mathbf{1}_{b_2 + a \mathbb{F}_p} \right) 
&= \sum_{j \in \mathbb{F}_p} f(b_1+ja)
  -
  \sum_{j \in \mathbb{F}_p} f(b_2+ja)
\\
&= 
GD_a f(b_1)-GD_a f(b_2) 
\end{align*}
hold, the statement (\ref{statement:1}) holds if and only if 
\begin{enumerate}[(A)]
\setcounter{enumii}{1}
\item \label{statement:2} 
\(b_1 + a \mathbb{F}_p\) and \(b_2 + a \mathbb{F}_p\) are distinct parallel affine \(\mathbb{F}_p\)-lines and the equality \(T_f \left( \mathbf{1}_{b_1 + a \mathbb{F}_p}-\mathbf{1}_{b_2 + a \mathbb{F}_p} \right)=0\) holds for some \(a \in \mathbb{F}_q^{\times}\), some \(b_1 \in \mathbb{F}_q\) and some \(b_2 \in \mathbb{F}_q\).
\end{enumerate}
\endgroup
Since $T_f$ is $\mathbb{F}_p$-linear and the equality  $B_{f,n}^{(p)}=R_n^{(p)}\cap\ker T_f$ holds, Lemma~\ref{lem:rmwords} shows that the statement (\ref{statement:2}) holds if and only if $B_{f,n}^{(p)}$ contains a codeword of weight $2p$. 
The latter holds if and only if the condition (iii) fails (see Lemma~\ref{lem:parameter B}). 
\qedhere
\end{enumerate}
\end{proof}

\begin{remark}
\label{rem:Standard error correction capability}
For each non-negative integer $t$, put
\(\mathcal{H}_{n,t}^{(p)}
\coloneqq
\{
  e \in \mathbb{F}_p^{\mathbb{F}_q}
  \mid 
  \mathrm{wt}(e) \leq t
\} \).
A $p$-ary linear code $C$ of length $q$ corrects $\mathcal{H}_{n,t}^{(p)}$ if and only if $d_{\min}(C) \geq 2t+1$ \cite[Theorem~2.5.10]{LingXing2004}.
Lemma~\ref{lem:Reed-Muller} shows that $d_{\min}(R_n^{(p)})=2p$. 
Thus, $R_n^{(p)}$ corrects $\mathcal{H}_{n,p-1}^{(p)}$ but does not correct $\mathcal{H}_{n,p}^{(p)}$.
Theorem~\ref{thm:equiv}(c) shows that $f$ is a GAPN function on $\mathbb{F}_q$ if and only if the subcode $B_{f,n}^{(p)}$ of $R_n^{(p)}$ corrects $\mathcal{H}_{n,p}^{(p)}$.
\end{remark}

We now relate the two codes $E_{f,n}^{(p)}$ and $B_{f,n}^{(p)}$ by puncturing.

\begin{proposition}
\label{prop:puncturing}
Let $f \colon \mathbb{F}_q \to \mathbb{F}_q$ be a function. 
\begin{enumerate}[(i)]
\item
The equality $\pi_0(B_{f,n}^{(p)})=\pi_0(R_n^{(p)}) \cap E_{f,n}^{(p)}$ holds. 

\item
If $E_{f,n}^{(p)}$ is a cyclic code, then $\pi_0(B_{f,n}^{(p)})$ is also a cyclic code. 

\item
Assume that $p=2$. 
Then $\pi_0(B_{f,n}^{(2)})=E_{f,n}^{(2)}$.
Moreover, $B_{f,n}^{(2)}$ is obtained from $E_{f,n}^{(2)}$ by adjoining an overall parity-check coordinate. 
More precisely, the equality 
\[
B_{f,n}^{(2)}
=
\Set{
  \left(\sum_{x \in \mathbb{F}_q^\times} c_x,\,(c_x)_{x \in \mathbb{F}_q^\times}\right)
  |
  (c_x)_{x \in \mathbb{F}_q^\times} \in E_{f,n}^{(2)}
}
\]
holds. 
In particular, any codeword of $B_{f,n}^{(2)}$ has even weight.
\end{enumerate}
\end{proposition}

\begin{proof}
\begin{enumerate}[(i)]
\item
Let $c \in R^{(p)}_n$. 
Lemma~\ref{lem:RM orthogonality}(ii)--(iii) show that $c \in B_{f,n}^{(p)}$ if and only if $\pi_0(c) \in E_{f,n}^{(p)}$. 
Thus, the desired equality holds.

\item
Lemma~\ref{lem:RM affine invariant}(ii) shows that $\pi_0(R_n^{(p)})$ is cyclic.
Since $E_{f,n}^{(p)}$ is cyclic, $\pi_0(B_{f,n}^{(p)})=\pi_0(R_n^{(p)}) \cap E_{f,n}^{(p)}$ is also cyclic. 

\item
Assume that $p=2$. 
Lemma~\ref{lem:Reed-Muller} shows that 
\[
R_n^{(2)} = \left( \operatorname{RM}_2(1,n) \right)^{\perp} 
= 
\Set{ c \in \mathbb{F}_2^{\mathbb{F}_q}
	|
	\sum_{x\in\mathbb{F}_q} c_x=	\sum_{x\in\mathbb{F}_q} c_x x=0
}.
\]
Thus, the relations 
\[
\pi_0 \left( R_n^{(2)} \right)
=
\Set{
  c \in \mathbb{F}_2^{\mathbb{F}_q^\times}
  |
  \sum_{x \in \mathbb{F}_q^\times} c_x x=0
}
\supseteq E_{f,n}^{(2)}
\]
hold, which implies that $\pi_0(B_{f,n}^{(2)})=\pi_0(R_n^{(2)}) \cap E_{f,n}^{(2)} = E_{f,n}^{(2)}$. 
Lemma~\ref{lem:RM orthogonality}(i) shows that for any $c = (c_x)_{x \in \mathbb{F}_q} \in B_{f,n}^{(2)} \subseteq R_n^{(2)}$, the equality $c_0=\sum_{x \in \mathbb{F}_q^\times} c_x$ holds. 
Therefore, the desired description of $B_{f,n}^{(2)}$ holds.
\qedhere
\end{enumerate}
\end{proof}

\begin{remark}
Let $p=2$, let $n>3$ and let $d$ be an odd integer with $3 \leq d < q-1$.
In characteristic~$2$, the GAPN and APN properties coincide (see Definition~\ref{def:GAPN}(i)--(ii)).
Examples~\ref{ex:E2} and \ref{ex:err2} show that \(E_{d,n}^{(2)}=C_{d,n}^{(2)}\) and \(\mathcal{E}_n^{(2)}=\mathcal{H}_{n,2}^{(2),\times}\), respectively.
Proposition~\ref{prop:puncturing}(iii) implies that $d_{\min}(B_{d,n}^{(2)})>4$ if and only if $d_{\min}(C_{d,n}^{(2)})\geq 5$. 
Thus, for monomial functions in characteristic~$2$, Theorem~\ref{thm:equiv} recovers Theorem~\ref{thm:APN code}. 
In this sense, Theorem~\ref{thm:equiv} extends Theorem~\ref{thm:APN code} to GAPN functions in arbitrary characteristic.
\end{remark}

\subsection{Cyclicity and the largest cyclic subcode}
\label{subsec:cyclic}

Proposition~\ref{prop:puncturing}(ii) shows that if $E_{f,n}^{(p)}$ is cyclic, then $\pi_0(B_{f,n}^{(p)})$ is also cyclic.
We first give a necessary and sufficient condition on $f$
for $E_{f,n}^{(p)}$ to be cyclic.

With respect to the coordinate order $\alpha^0,\alpha^1,\ldots,\alpha^{q-2}$ fixed in Subsection~\ref{subsec:coding theory}, the cyclic shift $T \colon \mathbb{F}_p^{\mathbb{F}_q^{\times}} \to \mathbb{F}_p^{\mathbb{F}_q^{\times}}$ is given by
\[
(Tc)_x=c_{\alpha^{-1}x}
\quad (x \in \mathbb{F}_q^{\times}).
\]

\begin{proposition}
\label{prop:cyclic general}
The following are equivalent:
\begin{enumerate}[(i)]
\item
the code $E^{(p)}_{f,n}$ is cyclic;

\item
there exist $\mathbb{F}_p$-linear maps $A \colon \mathbb{F}_q \to \mathbb{F}_q$ and $B \colon \mathbb{F}_q \to \mathbb{F}_q$ such that
\[
f(\alpha x)-f(0)
=
A\bigl(f(x)-f(0)\bigr)+B(x^{p-1})
\]
for any $x \in \mathbb{F}_q^\times$.
\end{enumerate}
\end{proposition}

\begin{proof}
For any $c \in \mathbb{F}_p^{\mathbb{F}_q^{\times}}$, the following equalities hold: 
\begin{align*}
S_{p-1}(Tc)
&=
\sum_{x \in \mathbb{F}_q^{\times}} c_{\alpha^{-1}x}x^{p-1}
=
\sum_{x \in \mathbb{F}_q^{\times}} c_x(\alpha x)^{p-1}
=
\alpha^{p-1} S_{p-1}(c)
\quad \mbox{and}\\
S_f(Tc)
&=
\sum_{x \in \mathbb{F}_q^{\times}} c_{\alpha^{-1}x}\bigl(f(x)-f(0)\bigr)
=
\sum_{x \in \mathbb{F}_q^{\times}} c_x\bigl(f(\alpha x)-f(0)\bigr).
\end{align*}

Assume that the statement (i) holds. 
Then for any $c \in E^{(p)}_{f,n}$, the relation $Tc \in E^{(p)}_{f,n}$ holds, which implies that $S_f(Tc)=0$. 
Define an $\mathbb{F}_p$-linear map $\phi \colon \mathbb{F}_p^{\mathbb{F}_q^{\times}} \to \mathbb{F}_q$ by $\phi(c) \coloneqq S_f(Tc)$.
Since $\ker S^{(p)}_{f,n}=E^{(p)}_{f,n} \subseteq \ker\phi$, Lemma~\ref{lem:linear factorization} shows that there exists an $\mathbb{F}_p$-linear map $\psi \colon \mathbb{F}_q \times \mathbb{F}_q \to \mathbb{F}_q$ such that $\phi=\psi \circ S^{(p)}_{f,n}$. 
Define $\mathbb{F}_p$-linear maps $A \colon \mathbb{F}_q \to \mathbb{F}_q$ and $B \colon \mathbb{F}_q \to \mathbb{F}_q$ by $A(v) \coloneqq \psi(0,v)$ and $B(u) \coloneqq \psi(u,0)$, respectively.
Then for any $c \in \mathbb{F}_p^{\mathbb{F}_q^{\times}}$, the equalities 
\begin{align*}
\sum_{x \in \mathbb{F}_q^{\times}} c_x\bigl(f(\alpha x)-f(0)\bigr)
&=
S_f(Tc) 
= \psi \left( S_{p-1}(c), S_{f}(c) \right) 
= 
B\bigl(S_{p-1}(c)\bigr)+A\bigl(S_f(c)\bigr)\\
&=
\sum_{x \in \mathbb{F}_q^{\times}} c_x
\bigl(A(f(x)-f(0))+B(x^{p-1})\bigr)
\end{align*}
hold. 
Let $x \in \mathbb{F}_q^{\times}$. 
If $c=\mathbf{1}_{\{x\}}$, then the equality in the statement (ii) holds.

Assume that the statement (ii) holds. 
Then the equalities above and the $\mathbb{F}_p$-linearity of $A$ and $B$ show that for any $c \in \mathbb{F}_p^{\mathbb{F}_q^{\times}}$, 
\[
S_{p-1}(Tc)=\alpha^{p-1}S_{p-1}(c)
\quad \mbox{and} \quad 
S_f(Tc)=A\bigl(S_f(c)\bigr)+B\bigl(S_{p-1}(c)\bigr).
\]
If $c \in E^{(p)}_{f,n}$, then $S_{p-1}(c)=S_f(c)=0$, which implies that $S^{(p)}_{f,n}(Tc)=0$.
Thus, the relation $T(E^{(p)}_{f,n}) \subseteq E^{(p)}_{f,n}$ holds.
Therefore, the statement (i) holds. 
\end{proof}

We now determine the generator polynomial of the largest cyclic subcode of $E^{(p)}_{f,n}$.

\begin{definition}
\label{maximal cyclic}
\begin{enumerate}[(i)]
\item
Write the polynomial representation of $f \colon \mathbb{F}_q \to \mathbb{F}_q$ as
\[
f(x)=f(0)+\sum_{r=1}^{q-1} a_r x^r,
\quad a_r \in \mathbb{F}_q.
\]
Define the polynomial $g^{(p)}_{f,n}(Z) \in \mathbb{F}_p[Z]$ by
\[
g^{(p)}_{f,n}(Z)
\coloneqq
\operatorname{lcm}\!\left(
  \{m_{\alpha^{p-1}}(Z)\}
  \cup
  \Set{ m_{\alpha^r}(Z) | 1\leq r\leq q-1,\ a_r\ne 0 }
\right),
\]
where $m_\beta(Z)$ denotes the monic minimal polynomial of
$\beta \in \mathbb{F}_q$ over $\mathbb{F}_p$.

\item
Let $E^{(p),\mathrm{cyc}}_{f,n}$ denote the $p$-ary cyclic code of length $q-1$ with generator polynomial $g^{(p)}_{f,n}(Z)$.
\end{enumerate}
\end{definition}

\begin{proposition}
\label{prop:generator polynomial general E}
The code $E^{(p),\mathrm{cyc}}_{f,n}$ is the largest cyclic subcode of $E^{(p)}_{f,n}$. In particular, the following equality holds: 
\[
E^{(p),\mathrm{cyc}}_{f,n}
=
\bigcap_{t=0}^{q-2} T^t(E^{(p)}_{f,n}).
\]
\end{proposition}

\begin{proof}
For each $c=(c_x)_{x \in \mathbb{F}_q^{\times}} \in \mathbb{F}_p^{\mathbb{F}_q^{\times}}$, put 
\(
c(Z) \coloneqq \sum_{j=0}^{q-2} c_{\alpha^j} Z^j \in \mathbb{F}_p[Z]
\). 
Then
\begin{align*}
S_{p-1}(c)
&=
\sum_{j=0}^{q-2} c_{\alpha^j}(\alpha^{j})^{p-1}
=
c(\alpha^{p-1}) 
\quad \mbox{and}\\
S_f(c)
&=
\sum_{j=0}^{q-2} c_{\alpha^j}\bigl(f(\alpha^j)-f(0)\bigr)
=
\sum_{r=1}^{q-1} a_r \sum_{j=0}^{q-2} c_{\alpha^j} \alpha^{jr}
=
\sum_{r=1}^{q-1} a_r c(\alpha^r).
\end{align*}

Definition~\ref{maximal cyclic} shows that if $c \in E^{(p),\mathrm{cyc}}_{f,n}$, then 
\[
c(\alpha^{p-1})=0
\quad \mbox{and} \quad 
c(\alpha^r)=0
\quad \text{for any } 1 \leq r \leq q-1 \quad 
\text{with } a_r \ne 0.
\]
Thus, the equalities $S_{p-1}(c)=S_f(c)=0$ hold, which implies that $E^{(p),\mathrm{cyc}}_{f,n} \subseteq E^{(p)}_{f,n}$.

To complete the proof, it suffices to show that any cyclic subcode of $E^{(p)}_{f,n}$ is contained in $E^{(p),\mathrm{cyc}}_{f,n}$. 
Let $C$ be a cyclic subcode of $E^{(p)}_{f,n}$, let $c \in C$ and let $t$ be an integer with $0 \leq t \leq q-2$.  
Then the relations $T^t c \in C \subseteq E^{(p)}_{f,n}$ hold.
Since
\[
(T^t c)(Z)
= \sum_{j=0}^{q-2} c_{\alpha^{j-t}} Z^j 
\equiv \sum_{i=0}^{q-2} c_{\alpha^i} Z^{i+t}
 \equiv Z^t c(Z)
 \mod (Z^{q-1}-1),
\] 
the following equalities hold: 
\[
0
=
S_f(T^t c)
=
\sum_{r=1}^{q-1} a_r (T^t c)(\alpha^r)
=
\sum_{r=1}^{q-1} \alpha^{tr}\bigl(a_r c(\alpha^r)\bigr).
\]
The matrix $\bigl(\alpha^{tr}\bigr)_{0 \leq t \leq q-2,\,1 \leq r \leq q-1}$ is a Vandermonde matrix on the $q-1$ distinct elements $\alpha$, $\alpha^2$, $\ldots$, $\alpha^{q-1}$. 
Since this matrix is invertible, the equality $a_r c(\alpha^r)=0$ holds for any $1 \leq r \leq q-1$.
Thus, the equality $c(\alpha^r)=0$ holds for any $1 \leq r \leq q-1$ with $a_r \ne 0$. 
Since $c \in C \subseteq E^{(p)}_{f,n}$, the equalities $c(\alpha^{p-1})=S_{p-1}(c)=0$ hold. 
Therefore, Definition~\ref{maximal cyclic} shows that $g^{(p)}_{f,n}(Z)$ divides $c(Z)$ and $c \in E^{(p),\mathrm{cyc}}_{f,n}$. 
As a consequence, any cyclic subcode of $E^{(p)}_{f,n}$ is contained in $E^{(p),\mathrm{cyc}}_{f,n}$.
\end{proof}

\begin{corollary}
\label{cor:cyclic monomial}
The code $E^{(p)}_{d,n}$ is cyclic, and its generator polynomial is
\[
\operatorname{lcm}\bigl(m_{\alpha^{p-1}}(Z),m_{\alpha^d}(Z)\bigr).
\]
\end{corollary}

\begin{proof}
Since $f_d(\alpha x)=\alpha^d f_d(x)$ and $f_d(0)=0$, the statement (ii) in Proposition~\ref{prop:cyclic general} holds with $A(v)=\alpha^d v$ and $B=0$.
Thus, the code $E^{(p)}_{d,n}$ is cyclic. 
Definition~\ref{maximal cyclic} and Proposition~\ref{prop:generator polynomial general E} show that the generator polynomial of $E^{(p)}_{d,n}$ is $\operatorname{lcm}(m_{\alpha^{p-1}}(Z),m_{\alpha^d}(Z))$.
\end{proof}

\begin{corollary}
\label{cor:puncturing max cyc}
The largest cyclic subcode of $\pi_0(B^{(p)}_{f,n})$ is
\[
\bigcap_{t=0}^{q-2} T^t\bigl(\pi_0(B^{(p)}_{f,n})\bigr)
=
\pi_0(R_n^{(p)}) \cap E^{(p),\mathrm{cyc}}_{f,n}.
\]
Its generator polynomial is the least common multiple of the generator polynomial of $\pi_0(R_n^{(p)})$ and $g^{(p)}_{f,n}(Z)$.
\end{corollary}

\begin{proof}
Lemma~\ref{lem:RM affine invariant}(ii) shows that the code $\pi_0(R_n^{(p)})$ is cyclic. 
Propositions~\ref{prop:puncturing}(i) and \ref{prop:generator polynomial general E} show that \begin{align*}
\bigcap_{t=0}^{q-2} T^t\bigl(\pi_0(B^{(p)}_{f,n})\bigr)
&=
\bigcap_{t=0}^{q-2}
T^t\bigl(\pi_0(R_n^{(p)}) \cap E^{(p)}_{f,n}\bigr)
=
\pi_0(R_n^{(p)}) \cap
\bigcap_{t=0}^{q-2} T^t(E^{(p)}_{f,n})
\\
&=
\pi_0(R_n^{(p)}) \cap E^{(p),\mathrm{cyc}}_{f,n}. 
\end{align*}
The generator polynomial of the intersection of two cyclic codes is the least common multiple of their generator polynomials.
\end{proof}

\subsection{Equality of codes and equivalence of functions}
\label{subsec:equiv}

For each of the two constructions, we determine when two functions define the same code.

\begin{proposition}
\label{prop:equiv E}
Let $f \colon \mathbb{F}_q \to \mathbb{F}_q$ and $g \colon \mathbb{F}_q \to \mathbb{F}_q$ be functions.
The following are equivalent:
\begin{enumerate}[(i)]
\item
$E^{(p)}_{f,n}=E^{(p)}_{g,n}$;

\item
there exist an $\mathbb{F}_p$-linear automorphism
$A \colon \mathbb{F}_q \to \mathbb{F}_q$ and an $\mathbb{F}_p$-linear map
$B \colon \mathbb{F}_q \to \mathbb{F}_q$ such that
\[
g(x)-g(0)
=
A\bigl(f(x)-f(0)\bigr)+B(x^{p-1})
\]
for any $x \in \mathbb{F}_q^\times$.
\end{enumerate}
\end{proposition}

\begin{proof}
Assume that the statement (i) holds. 
Put $U \coloneqq \ker S_{p-1}$. 
Then 
\[
\ker\bigl(S_{f}|_U\bigr)
=
E^{(p)}_{f,n}
=
E^{(p)}_{g,n}
=
\ker\bigl(S_{g}|_U\bigr).
\]
Lemma~\ref{lem:linear factorization} shows that there exists an $\mathbb{F}_p$-linear automorphism $A$ of $\mathbb{F}_q$ such that
\(
S_{g}|_U=A \circ \bigl(S_{f}|_U\bigr)
\). 
Thus, the relations $\ker S_{p-1} = U \subseteq \ker(S_{g}-A \circ S_{f})$ hold.
Lemma~\ref{lem:linear factorization} shows that there exists an $\mathbb{F}_p$-linear map $B \colon \mathbb{F}_q \to \mathbb{F}_q$ such that
\(
S_{g}-A \circ S_{f}=B \circ S_{p-1}
\). 
Let $x \in \mathbb{F}_q^{\times}$. 
Then the equalities 
\begin{align*}
g(x) - g(0) 
= S_{g} (\mathbf{1}_{\{x\}}) 
= \left( A \circ S_{f} + B \circ S_{p-1} \right) (\mathbf{1}_{\{x\}}) 
= A (f(x) - f(0)) + B (x^{p-1})
\end{align*}
hold. 
Thus, the equality in the statement (ii) holds. 

Assume that the statement (ii) holds. 
Let $c \in \mathbb{F}_p^{\mathbb{F}_q^{\times}}$. 
Since $A$ and $B$ are $\mathbb{F}_p$-linear, the equality 
\(
S_{g}(c)=A\bigl(S_{f}(c)\bigr)+B\bigl(S_{p-1}(c)\bigr)
\) holds. 
Since $A$ is injective, if $S_{p-1}(c)=0$, then the following are equivalent: $S_{f}(c)=0$; $S_{g}(c)=0$. 
Thus, the equalities 
\(
E^{(p)}_{g,n}
=
\ker S^{(p)}_{g,n}
=
\ker S^{(p)}_{f,n}
=
E^{(p)}_{f,n}
\) hold.
\end{proof}

\begin{proposition}
\label{prop:equiv B}
Let $f \colon \mathbb{F}_q \to \mathbb{F}_q$ and $g \colon \mathbb{F}_q \to \mathbb{F}_q$ be functions.
The following are equivalent:
\begin{enumerate}[(i)]
\item
$B^{(p)}_{f,n}=B^{(p)}_{g,n}$;

\item
there exist an $\mathbb{F}_p$-linear automorphism
$A \colon \mathbb{F}_q \to \mathbb{F}_q$ and a function
$H \colon \mathbb{F}_q \to \mathbb{F}_q$  with $d^\circ(H) \leq p-1$ such that
\(
g=A \circ f+H
\). 
\end{enumerate}
\end{proposition}

\begin{proof}
Assume that the statement (i) holds. 
Since $\ker (T_{f} |_{R^{(p)}_n}) = B^{(p)}_{f, n} = B^{(p)}_{g, n} = \ker (T_{g} |_{R^{(p)}_n})$, Lemma~\ref{lem:linear factorization} shows that there exists an $\mathbb{F}_p$-linear automorphism $A$ of $\mathbb{F}_q$ such that $T_{g}(c)=A(T_{f}(c))$ for any $c\in R_n^{(p)}$. 
Put $H \coloneqq g-A \circ f$. For any $c \in R_n^{(p)}$, the equalities
\[
\sum_{x \in \mathbb{F}_q} c_x H(x)
=
T_{g}(c)-A\bigl(T_{f}(c)\bigr)
=0
\]
hold. 
Lemma~\ref{lem:RM degree criterion}(i) shows that $d^\circ(H) \leq p-1$.
Thus, the statement (ii) holds. 

Assume that the statement (ii) holds. 
Since $d^\circ(H) \leq p-1$, Lemma~\ref{lem:RM degree criterion}(i) shows that 
\[
T_{g}(c)
=
A\bigl(T_{f}(c)\bigr)+\sum_{x \in \mathbb{F}_q} c_x H(x)
=
A\bigl(T_{f}(c)\bigr)
\]
for any $c \in R_n^{(p)}$.
Since $A$ is injective, the equalities 
\[
B^{(p)}_{g,n}
=
\ker T_{g} \cap R_n^{(p)}
=
\ker T_{f} \cap R_n^{(p)}
=
B^{(p)}_{f,n}
\]
hold. 
Thus, the statement (i) holds. 
\end{proof}

\begin{remark}
Two functions $f \colon \mathbb{F}_q \to \mathbb{F}_q$ and $g \colon \mathbb{F}_q \to \mathbb{F}_q$ are said to be \emph{generalized extended affine} (GEA) \emph{equivalent} if there exist $\mathbb{F}_p$-affine permutations $A_1,A_2$ of $\mathbb{F}_q$ and a function $H \colon \mathbb{F}_q \to \mathbb{F}_q$ with $d^{\circ}(H) \leq p-1$ such that \(g=A_1 \circ f \circ A_2+H\) \cite[Definition~2]{OS2021}.
We write $f \sim_{\mathrm{GEA}} g$ in this case.

Lemma~\ref{lem:RM orthogonality}(i) shows that the restriction of $\pi_0$ to $R_n^{(p)}$ is injective. 
Thus, Proposition~\ref{prop:puncturing}(i) shows that
if $E_{f,n}^{(p)}=E_{g,n}^{(p)}$, then
$B_{f,n}^{(p)}=B_{g,n}^{(p)}$.
Moreover, Proposition~\ref{prop:equiv B} shows that if $B^{(p)}_{f,n}=B^{(p)}_{g,n}$, then $f \sim_{\mathrm{GEA}} g$.
The converse of this last implication fails in general.
Proposition~\ref{prop:GEA B} characterizes GEA equivalence in terms of affine coordinate permutations.
\end{remark}

Let $P$ be an $\mathbb{F}_p$-affine permutation of $\mathbb{F}_q$.
For any function $f \colon \mathbb{F}_q \to \mathbb{F}_q$, the following equality holds:
\[
B^{(p)}_{f \circ P,n}
=
\Pi_{P^{-1}} \left( B^{(p)}_{f,n} \right).
\]
Indeed, for any $c \in R_n^{(p)}$, the equalities 
\[
T_{f \circ P}(c)
=
\sum_{x \in \mathbb{F}_q} c_x f(P(x))
=
\sum_{y \in \mathbb{F}_q} c_{P^{-1}(y)} f(y)
=
T_f(\Pi_P c)
\]
hold. 
Lemma~\ref{lem:RM affine invariant}(i) shows that $\Pi_P (R_n^{(p)}) = R_n^{(p)}$. 
Thus, the relation $c \in B^{(p)}_{f \circ P,n}$ holds if and only if $\Pi_P c \in B^{(p)}_{f,n}$ holds.
The desired equality follows from $\Pi_P^{-1}=\Pi_{P^{-1}}$.

\begin{proposition}
\label{prop:GEA B}
Let $f \colon \mathbb{F}_q \to \mathbb{F}_q$ and $g \colon \mathbb{F}_q \to \mathbb{F}_q$ be functions.
The following are equivalent:
\begin{enumerate}[(i)]
\item
$f \sim_{\mathrm{GEA}} g$;

\item
there exists an $\mathbb{F}_p$-affine permutation $P$ of $\mathbb{F}_q$ such that
\(
B^{(p)}_{g,n}=\Pi_P\bigl(B^{(p)}_{f,n}\bigr).
\)
\end{enumerate}
\end{proposition}

\begin{proof}
It suffices to show that $f \sim_{\mathrm{GEA}} g$ if and only if \(B^{(p)}_{g,n}= B^{(p)}_{f \circ P^{-1},n}\) for some $\mathbb{F}_p$-affine permutation $P$ of $\mathbb{F}_q$. 
By the definition of GEA equivalence, the relation $f \sim_{\mathrm{GEA}} g$ holds if and only if 
\begin{enumerate}[(A)]
\item \label{statement:1 of GEA}
$g = A_1 \circ f \circ A_2 + H$ for some $\mathbb{F}_p$-affine permutations $A_1$ and $A_2$ of $\mathbb{F}_q$ and some function $H \colon \mathbb{F}_q \to \mathbb{F}_q$ with $d^{\circ}(H) \leq p-1$. 
\end{enumerate}
Since for any $\mathbb{F}_p$-affine permutation $A_1$ and any function $H \colon \mathbb{F}_q \to \mathbb{F}_q$,  the function $x \mapsto A_1(x) - A_1(0)$ is an $\mathbb{F}_p$-linear automorphism of $\mathbb{F}_q$ and the function $x \mapsto H(x) + A_1(0)$ has algebraic degree $d^{\circ}(H)$, the statement (\ref{statement:1 of GEA}) holds if and only if 
\begin{enumerate}[(A)]
\setcounter{enumi}{1}
\item \label{statement:2 of GEA} 
$g = A \circ f \circ P^{-1} + H$ for some $\mathbb{F}_p$-linear automorphism $A \colon \mathbb{F}_q \to \mathbb{F}_q$, some $\mathbb{F}_p$-affine permutation $P$ of $\mathbb{F}_q$ and some function $H \colon \mathbb{F}_q \to \mathbb{F}_q$ with $d^{\circ}(H) \leq p-1$. 
\end{enumerate}
Proposition~\ref{prop:equiv B} shows that the statement (\ref{statement:2 of GEA}) holds if and only if \(B^{(p)}_{g,n}= B^{(p)}_{f \circ P^{-1},n}\) for some $\mathbb{F}_p$-affine permutation $P$ of $\mathbb{F}_q$. 
\end{proof}

\section{$p$-exceptionality and code parameters}
\label{sec:main 2}

Throughout this section, let $p$ be a prime number, let $n \geq 2$ be an integer and put $q \coloneqq p^n$.
Let $f \colon \mathbb{F}_q \to \mathbb{F}_q$ be a function.
For a positive integer $d$, put $f_d(x) \coloneqq x^d \in \mathbb{F}_p[x]$.

\subsection{Redundancy bounds for cyclic codes}
\label{subsec:prime degree}

To prove the optimality assertion in Theorem~\ref{thm:excep GAPN code}(ii)(a), we give a lower bound on the redundancy of cyclic codes that correct $\mathcal{E}_n^{(p)}$.
We first determine the number of error patterns in $\mathcal{E}_n^{(p)}$.

\begin{lemma}\label{lem:number}
The equality $|\mathcal{E}^{(p)}_n|=1+p^{n-1}(q-1)$ holds.
\end{lemma}

\begin{proof}
Let $L_i=b_i+a_i\mathbb{F}_p$ for each $i \in \{1,2\}$, where $a_i \in \mathbb{F}_q^\times$ and $b_i \in \mathbb{F}_q$.
Then $L_1=L_2$ if and only if $b_1-b_2 \in a_1\mathbb{F}_p=a_2\mathbb{F}_p$.
Thus, there exist $(q-1)/(p-1)$ possible directions, and there exist $q/p$ distinct lines for a fixed direction.  Therefore, the total number of affine $\mathbb{F}_p$-lines is
\[
\frac{q-1}{p-1}\cdot\frac{q}{p}
=
\frac{p^{n-1}(q-1)}{p-1}.
\]
For each $i \in \{1,2\}$, let $\lambda_i \in \mathbb{F}_p^\times$.
Then $e_{\lambda_1,L_1}=e_{\lambda_2,L_2}$ if and only if
$(\lambda_1,L_1)=(\lambda_2,L_2)$.
Thus, there exist $p-1$ distinct non-zero error patterns  for a fixed affine $\mathbb{F}_p$-line. 
Including the zero error pattern gives the desired equality.
\end{proof}

\begin{lemma}
\label{lem:redundancy}
Let $C$ be a $p$-ary linear code of length $q-1$ that corrects $\mathcal{E}^{(p)}_n$. Then $\rho(C) \geq 2n-1$.
\end{lemma}

\begin{proof}
Since $n \geq 2$, Lemmas~\ref{lem:syndrome}(ii) and~\ref{lem:number} show that 
\[
p^{\rho(C)}
\geq |\mathcal{E}^{(p)}_n|
=
1+p^{n-1}(q-1)
=
1+p^{2n-1}-p^{n-1}
>
p^{2n-2}. 
\]
Since $\rho(C)$ is an integer, the inequality $\rho(C) \geq 2n-1$ holds.
\end{proof}

For cyclic codes, we give a stronger lower bound when $n$ is a prime number greater than $p$.

\begin{lemma}
\label{lem:cyclicbound}
Let $n$ be a prime number with $n>p$.
If $C$ is a $p$-ary cyclic code of length $q-1$ that corrects $\mathcal{E}^{(p)}_n$, then $\rho(C) \geq 2n$.
\end{lemma}

\begin{proof}
Lemma~\ref{lem:redundancy} shows that $\rho(C) \geq 2n-1$. 
Thus, it suffices to show that $\rho(C) \ne 2n-1$. 
Assume that $\rho(C)=2n-1$, and let $g(Z)$ be the generator polynomial of $C$. 
Then $g(Z)$ divides $Z^{q-1}-1$ and the equalities $\deg g=\rho(C)=2n-1$ hold.
Since any root of $Z^{q-1}-1=0$ lies in $\mathbb{F}_q^\times$ and $[\mathbb{F}_q:\mathbb{F}_p]=n$ is a prime number, any irreducible factor of $Z^{q-1}-1$ over $\mathbb{F}_p$ has degree either $1$ or $n$. 
Any monic linear factor of $Z^{q-1}-1$ over $\mathbb{F}_p$ is of the form $Z-j$ for some $j \in \mathbb{F}_p^\times$, and its multiplicity equals one.
As a consequence, there exist non-negative integers $u$ and $v$ such that \(2n-1=\deg g=un+v\) and \(0 \leq v \leq p-1\).
Thus, the relations $(2-u)n = v+1 \leq p < n$ hold, which is absurd.
\end{proof}

We now apply Lemma~\ref{lem:cyclicbound} to the largest cyclic subcode of $E_{f,n}^{(p)}$.

\begin{proposition}
\label{prop:optimal}
Let $n$ be a prime number with $n>p$. 
Assume that $f$ is a GAPN function on $\mathbb{F}_{q}$. Then $E^{(p),\mathrm{cyc}}_{f,n}$ corrects $\mathcal{E}^{(p)}_n$ and the inequality \(\rho\bigl(E^{(p),\mathrm{cyc}}_{f,n}\bigr)
\geq 2n\) holds. 
Moreover, if $\deg g^{(p)}_{f,n}=2n$, then $E^{(p),\mathrm{cyc}}_{f,n}$ has minimum redundancy among all $p$-ary cyclic codes of length $q-1$ that correct $\mathcal{E}^{(p)}_n$.
\end{proposition}

\begin{proof}
Since $n$ is a prime number with $n > p$, the equality $\gcd(n,p-1)=1$ holds.
Theorem~\ref{thm:equiv}(a) shows that $E^{(p)}_{f,n}$ corrects $\mathcal{E}^{(p)}_n$.
Thus, the subcode $E^{(p),\mathrm{cyc}}_{f,n}$ of $E^{(p)}_{f,n}$ also corrects $\mathcal{E}^{(p)}_n$. 
Lemma~\ref{lem:cyclicbound} shows that \(\rho (E^{(p),\mathrm{cyc}}_{f,n}) \geq 2n\). 
Since $\deg g^{(p)}_{f,n} = \rho (E^{(p),\mathrm{cyc}}_{f,n})$, if $\deg g^{(p)}_{f,n}=2n$, then $E^{(p),\mathrm{cyc}}_{f,n}$ has minimum redundancy.
\end{proof}

\begin{corollary}
\label{cor:optimal}
Let $n$ be a prime number with $n>p$.
Assume that $f$ is a GAPN function on $\mathbb{F}_{q}$ and that $E^{(p)}_{f,n}$ is cyclic. Then $E^{(p)}_{f,n}$ corrects $\mathcal{E}^{(p)}_n$ and the equality  \(\dim_{\mathbb{F}_p} E^{(p)}_{f,n}=q-1-2n\) holds. 
In particular, its redundancy $2n$ is the minimum among all $p$-ary cyclic codes of length $q-1$ that correct $\mathcal{E}^{(p)}_n$.
\end{corollary}

\begin{proof}
Since $E^{(p)}_{f,n}$ is cyclic, the equality $E^{(p),\mathrm{cyc}}_{f,n} = E^{(p)}_{f,n}$ holds. 
Lemma~\ref{lem:redundancybound} and Proposition~\ref{prop:optimal} show that \(\rho(E^{(p)}_{f,n}) = 2n\), which implies that \(\dim_{\mathbb{F}_p} E^{(p)}_{f,n}=q-1-2n\). 
\end{proof}

\subsection{Coding-theoretic criteria for $p$-exceptionality}
\label{subsec:proof 2}

To prove our second main result (Theorem~\ref{thm:excep GAPN code}), we first show that a $p$-exceptional monomial GAPN function is a GAPN function on $\mathbb{F}_q$ for any sufficiently large prime number $n$. 
For each non-zero polynomial $h \in \mathbb{F}_p[x,y]$, put
\[
M(h)
\coloneqq
\max\Set{
  \deg h,\frac{\deg h(\deg h-1)}{2}
}.
\]

\begin{lemma}
\label{lem:geometry}
Assume that $h \in \mathbb{F}_p[x,y]$ is non-zero and has no absolutely irreducible factor defined over $\mathbb{F}_p$.
Then, for any prime number $n$ with $n>M(h)$, the relation \(V(h)(\mathbb{F}_{q}) \subseteq \mathbb{A}^2(\mathbb{F}_p)\) holds.
\end{lemma}

\begin{proof}
If $h$ is constant, then $V(h)(\mathbb{F}_q)$ is empty and the  assertion holds. 
Assume that $\deg h \geq 1$. 
Let \(h=\prod_{i=1}^s h_i^{e_i}\) be a prime factorization in $\overline{\mathbb{F}_p}[x,y]$. 
Put $d_i \coloneqq \deg h_i$ for each $1 \leq i \leq s$.
Let $\mathrm{Fb}$ denote the Frobenius automorphism of $\overline{\mathbb{F}_p}$ over $\mathbb{F}_p$.
Then $\mathrm{Fb}$ permutes the components $V(h_1)(\overline{\mathbb{F}_p}),\ldots,V(h_s)(\overline{\mathbb{F}_p})$ and fixes none of them since $h$ has no absolutely irreducible factor defined over $\mathbb{F}_p$.
Let $r_i$ denote the length of the Frobenius orbit of $V(h_i)(\overline{\mathbb{F}_p})$ for each $1 \leq i \leq s$. 
For any $1 \leq i \leq s$, any component in the Frobenius orbit of $V(h_i)(\overline{\mathbb{F}_p})$ has degree $d_i$. 
Thus, the inequality $r_i d_i \leq \deg h$ holds for any $1 \leq i \leq s$.
Since $n$ is a prime number with $n>M(h)$, for any \(1 \leq i \leq s\), the inequalities \(2 \leq r_i \leq \deg h < n\) and the relation $r_i \nmid n$ hold. 

Let $P \in V(h)(\mathbb{F}_{q})$. 
Then $P \in V(h_i)(\overline{\mathbb{F}_{p}})$ for some $1 \leq i \leq s$. 
Since $\mathrm{Fb}^n(P)=P$, the relation $P \in \mathrm{Fb}^n(V(h_i)(\overline{\mathbb{F}_{p}}))$ holds. 
Since $r_i \nmid n$, the inequality $\mathrm{Fb}^n(V(h_i)(\overline{\mathbb{F}_{p}})) \ne V(h_i)(\overline{\mathbb{F}_{p}})$ holds. 
Thus, the relations 
\[
V(h)(\mathbb{F}_{q}) \subseteq \Sigma
\coloneqq
\bigcup_{1 \leq i<j \leq s}
\left( V(h_i) \left( \overline{\mathbb{F}_{p}} \right) \cap V(h_j) \left( \overline{\mathbb{F}_{p}} \right) \right) 
\]
hold. 
B\'ezout's theorem shows that 
\begin{align*}
|V(h)(\mathbb{F}_{q})| &\leq 
|\Sigma|
\leq \sum_{1 \leq i<j \leq s} d_i d_j
=
\frac{1}{2}
\left(
  \left(\sum_{i=1}^s d_i\right)^2-\sum_{i=1}^s d_i^2
\right)
\leq
\frac{1}{2}
\left(\sum_{i=1}^s d_i\right)
\left(\sum_{i=1}^s d_i-1\right)
\\
&\leq \frac{\deg h (\deg h-1)}{2}
<n.
\end{align*}

Assume that \(V(h)(\mathbb{F}_{q}) \not \subseteq \mathbb{A}^2(\mathbb{F}_p)\). 
Let \(P \in V(h)(\mathbb{F}_{q}) \setminus \mathbb{A}^2(\mathbb{F}_p)\). 
Since $n$ is a prime number, the Frobenius orbit of $P$ has length $n$. 
This orbit is contained in $V(h)(\mathbb{F}_q)$ since $h$ is defined over $\mathbb{F}_p$.
Thus, the inequality \(|V(h)(\mathbb{F}_{q})| \geq n\) holds, which is absurd. 
\end{proof}

\begin{corollary}\label{cor:prime}
Assume that $f_d$ is a $p$-exceptional GAPN function.
Then $f_d$ is a GAPN function on $\mathbb{F}_{q}$ for any prime number $n$ with $n>M(\psi_d)$.
\end{corollary}

\begin{proof}
Proposition~\ref{prop:geom charct p-excep GAPN} shows that the polynomial $\psi_d$ is non-zero and has no absolutely irreducible factor defined over $\mathbb{F}_p$.
For any prime number $n$ with $n>M(\psi_d)$, Lemma~\ref{lem:geometry} shows that 
\(V(\psi_d)(\mathbb{F}_{q})
\subseteq \mathbb{A}^2(\mathbb{F}_p)
\subseteq V\bigl((x-y)^p-(x-y)\bigr)(\mathbb{F}_{q})\). 
Thus, Proposition~\ref{prop:geom charct GAPN} shows that $f_d$ is a GAPN function on $\mathbb{F}_{q}$.
\end{proof}

We now restate and prove Theorem~\ref{thm:excep GAPN code}, which is our second main result. 

\begin{theorem}
\label{thm:main}
Let $p$ be a prime number and let $d$ be a positive integer.
\begin{enumerate}[(i)]
\item
The following three conditions are equivalent:
\begin{enumerate}[(a)]
\item $f_d$ is a $p$-exceptional monomial GAPN function;
\item $E^{(p)}_{d,n}$ corrects $\mathcal{E}^{(p)}_n$
for infinitely many integers $n \geq 2$;
\item $d_{\min}(B^{(p)}_{d,n})>2p$ for infinitely many integers $n \geq 2$.
\end{enumerate}
\item
Assume that one of the equivalent conditions in (i) holds.
Then, for any prime number $n$ with $n>\max\{p,M(\psi_d)\}$, the following hold:
\begin{enumerate}[(a)]
\item
$E^{(p)}_{d,n}$ corrects $\mathcal{E}^{(p)}_n$ and has redundancy $2n$.
In particular, it has minimum redundancy among all $p$-ary cyclic codes of length $q-1$ that correct $\mathcal{E}^{(p)}_n$;
\item
$d_{\min}(B^{(p)}_{d,n})>2p$.
\end{enumerate}
\end{enumerate}
\end{theorem}

\begin{proof}
\begin{enumerate}[(i)]
\item
The equivalence of the conditions (a) and (c) follows from Theorem~\ref{thm:equiv}(c). 
Theorem~\ref{thm:equiv}(b) shows that the condition (b) implies the condition (a).
Let us prove that the condition (a) implies the condition (b). 
Assume that the condition (a) holds. 
For any prime number $n$ with $n>\max\{p,M(\psi_d)\}$, Corollary~\ref{cor:prime} shows that $f_d$ is a GAPN function on $\mathbb{F}_{q}$. 
Since $\gcd(n,p-1)=1$, Theorem~\ref{thm:equiv}(a) shows that $E^{(p)}_{d,n}$ corrects $\mathcal{E}^{(p)}_n$.
Since there exist infinitely many such prime numbers $n$, the condition (b) holds.

\item
Assume that the condition (a) in (i) holds, and let $n$ be a prime number with $n>\max\{p,M(\psi_d)\}$.
Corollary~\ref{cor:prime} shows that $f_d$ is a GAPN function on $\mathbb{F}_{q}$. 
Theorem~\ref{thm:equiv}(c) shows that $d_{\min}(B^{(p)}_{d,n})>2p$. 
Corollary~\ref{cor:cyclic monomial} shows that the code $E^{(p)}_{d,n}$ is cyclic. 
Since $n>p$, Corollary~\ref{cor:optimal} shows that $E^{(p)}_{d,n}$ corrects $\mathcal{E}^{(p)}_n$ and has redundancy $2n$. 
\qedhere
\end{enumerate}
\end{proof}

\subsection{Dimensions and minimum distances of the associated codes}
\label{subsec:code parameter}

To study the minimum distance of $E_{d,n}^{(p)}$, we first consider the code obtained by shortening $E_{d,n}^{(p)}$ to the non-zero points of an affine $\mathbb{F}_p$-line through the origin. 
For any non-zero linear code of length $N$, dimension $k$ and minimum distance $d_{\min}$, the Singleton bound gives $d_{\min} \leq N-k+1$.
A code attaining this bound is called a \emph{maximum distance separable} (MDS) \emph{code}.

\begin{proposition}
\label{prop:local}
Assume that $p \geq 5$ and $\gcd(d,p-1)=1$.
For each $a \in \mathbb{F}_q^\times$, put
\[
C_a
\coloneqq
\Set{
  (c_{at})_{t \in \mathbb{F}_p^\times}
  |
  c \in E_{d,n}^{(p)},\
  \operatorname{supp}(c) \subseteq a\mathbb{F}_p^\times
}.
\]
Then $C_a$ is an MDS code with parameters $[p-1,p-3,3]_p$.
Moreover, if $\gcd(n,p-1)=1$, then $d_{\min}(E_{d,n}^{(p)})=3$.
\end{proposition}

\begin{proof}
Let $a \in \mathbb{F}_q^{\times}$. 
For any $c \in \mathbb{F}_p^{\mathbb{F}_q^{\times}}$ with $\operatorname{supp}(c) \subseteq a\mathbb{F}_p^\times$, the following equalities hold: 
\begin{align*}
S_{p-1}(c)
&=
\sum_{t \in \mathbb{F}_p^\times} c_{at}(at)^{p-1}
=
a^{p-1}\sum_{t \in \mathbb{F}_p^\times} c_{at} 
\quad \mbox{and}\\
S_{f_d}(c)
&=
\sum_{t \in \mathbb{F}_p^\times} c_{at}(at)^d
=
a^d\sum_{t \in \mathbb{F}_p^\times} c_{at}t^d.
\end{align*}
Thus, when the coordinates of $C_a$ are indexed by $t \in \mathbb{F}_p^\times$, the equality
\[
C_a
=
\Set{
  (z_t)_{t \in \mathbb{F}_p^\times} \in \mathbb{F}_p^{\mathbb{F}_p^\times}
  |
  \sum_{t \in \mathbb{F}_p^\times} z_t
  =
  \sum_{t \in \mathbb{F}_p^\times} z_t t^d
  =0
}
\]
holds.
Write $\mathbb{F}_p^\times=\{t_1,\ldots,t_{p-1}\}$.
Since $\gcd(d,p-1)=1$, the map $t \mapsto t^d$ permutes $\mathbb{F}_p^\times$. 
Thus, any two columns of the parity-check matrix
\[
H_a=
\begin{pmatrix}
1     & 1     & \cdots & 1\\
t_1^d & t_2^d & \cdots & t_{p-1}^d
\end{pmatrix}
\]
for $C_a$ are linearly independent, which implies that $H_a$ has rank two and the equality $\dim _{\mathbb{F}_p}C_a=p-3$ holds. 
Since $p-1 \geq 4$ and any three columns of $H_a$ are linearly dependent, the equality $d_{\min}(C_a)=3$ holds. 
Thus, $C_a$ is an MDS code with parameters $[p-1,p-3,3]_p$.

Assume that $\gcd(n,p-1)=1$. 
Let us show that $d_{\min} (E_{d,n}^{(p)}) = 3$. 
By the definition of \(C_a\), any codeword of \(C_a\) extends by zero outside \(a\mathbb{F}_p^\times\) to a codeword of \(E_{d,n}^{(p)}\) of the same weight. 
Thus, the relations \(d_{\min}(E_{d,n}^{(p)}) \leq d_{\min}(C_a)=3\) hold.
Let $c \in E_{d,n}^{(p)} \setminus \{0\}$. 
Definition~\ref{def:GAPN code}(i) shows that 
\[
\sum_{x \in \mathbb{F}_q^\times} c_x x^{p-1}
  =0
\quad \mbox{and} \quad 
  \sum_{x \in \mathbb{F}_q^\times} c_x x^d
  =0.
\]
Thus, the inequality $\operatorname{wt}(c) \ne 1$ holds. 
Assume that $\operatorname{wt}(c) = 2$. 
Then there exist 
$x \in \mathbb{F}_q^\times$, 
$y \in \mathbb{F}_q^\times$, 
$u \in \mathbb{F}_p^\times$ and 
$v \in \mathbb{F}_p^\times$ such that
\(x \ne y\), \(ux^{p-1}+vy^{p-1}=0\) and \(ux^d+vy^d=0\).
Thus, the equality $(y/x)^{p-1}=-u/v$ holds, which implies that 
\(
(-u/v)^n
= \operatorname{N}_{q/p}(-u/v)
= \operatorname{N}_{q/p}(y/x)^{p-1}
= 1\). 
Since $\gcd(n,p-1)=1$, the equality $v=-u$ holds. 
Thus, the equalities \((y/x)^{p-1}=1\) and \((y/x)^d=1\) hold. 
Since $\gcd(d,p-1)=1$, the equality $y/x=1$ holds, which is absurd. 
Therefore, the equality $d_{\min}(E_{d,n}^{(p)})=3$ holds.
\end{proof}

\begin{remark} \label{rem:min dis and GAPN}
The minimum distance of $E_{d,n}^{(p)}$ alone does not characterize the GAPN property in general. 
The reason is as follows. 

Assume that $p \geq 5$, $n \geq 3$ and $\gcd(n,p-1)=1$.
Both $1$ and $2p-1$ are relatively prime to $p-1$.
Thus, Proposition~\ref{prop:local} shows that  $d_{\min}(E_{1,n}^{(p)})=d_{\min}(E_{2p-1,n}^{(p)})=3$.
On the other hand, Proposition~\ref{prop:GAPN condition d}(i) shows that $f_1$ is not a GAPN function on $\mathbb{F}_q$, and Theorem~3.4 with $i=1$ in \cite{KT2017} shows that $f_{2p-1}$ is a GAPN function on $\mathbb{F}_q$.
\end{remark}

\begin{corollary}\label{cor:parameter E}
Assume that $p \geq 5$ and that one of the equivalent conditions in Theorem~\ref{thm:main}(i) holds. 
For any prime number $n$ with $n>\max\{p,M(\psi_d)\}$, the code $E_{d,n}^{(p)}$ has parameters $[q-1,q-1-2n,3]_p$.
\end{corollary}

\begin{proof}
Proposition~\ref{prop:GAPN condition d}(ii) shows that $\gcd(d,p-1)=1$ since $f_d$ is a $p$-exceptional GAPN function. 
Since $n$ is a prime number with $n > p$, the equality $\gcd(n,p-1)=1$ holds. 
Theorem~\ref{thm:main}(ii)(a) shows that $\dim_{\mathbb{F}_p} E_{d,n}^{(p)} = q-1-2n$. 
Proposition~\ref{prop:local} shows that $d_{\min} (E_{d,n}^{(p)}) = 3$. 
\end{proof}

\begin{remark}
Theorem~\ref{thm:main}(ii)(a) shows that for any sufficiently large prime number $n$, the cyclic code $E_{d,n}^{(p)}$ associated with a $p$-exceptional monomial GAPN function corrects $\mathcal{E}_n^{(p)}$ and has minimum redundancy among all $p$-ary cyclic codes of the same length that correct $\mathcal{E}_n^{(p)}$.
For $p \geq 5$, Corollary~\ref{cor:parameter E} gives $d_{\min}(E_{d,n}^{(p)})=3$, so its unique decoding radius in the Hamming metric is one. 
Nevertheless, it uniquely corrects any error pattern in $\mathcal{E}_n^{(p)}$, and any non-zero pattern in this set has weight $p-1$ or $p$.
Thus, restricting the form of the admissible errors allows the code to correct errors beyond its unique decoding radius.
\end{remark}

We now study the dimension and minimum distance of $B_{f,n}^{(p)}$.

\begin{proposition}
\label{prop:rmrank}
\begin{enumerate}[(i)]
\item
Let $C$ be a subcode of $R_n^{(p)}$. 
If $d_{\min}(C)>2p$, then 
\[
\dim_{\mathbb{F}_p} R_n^{(p)}-\dim_{\mathbb{F}_p} C \geq n-1.
\]

\item
If $f$ is a GAPN function on $\mathbb{F}_q$, then
\[
n-1
\leq
\dim_{\mathbb{F}_p} R_n^{(p)}-\dim_{\mathbb{F}_p} B_{f,n}^{(p)}
\leq n.
\]

\item
Assume that $n \geq 3$ and that $f$ is GEA equivalent to a monomial GAPN function on $\mathbb{F}_q$. Then
\[
\dim_{\mathbb{F}_p} R_n^{(p)}-\dim_{\mathbb{F}_p} B_{f,n}^{(p)}=n.
\]
In particular, the following equality holds: 
\[
\dim_{\mathbb{F}_p} B_{f,n}^{(p)}
=
q-\binom{n+p-1}{p-1}-n.
\]
\end{enumerate}
\end{proposition}

\begin{proof}
\begin{enumerate}[(i)]
\item
Let $a \in \mathbb{F}_q^\times$ and let $b_0$, $b_1$, $\ldots$, $b_{p^{n-1}-1}$ be representatives for $\mathbb{F}_q / a\mathbb{F}_p$. 
For each $0 \leq i \leq p^{n-1}-1$, put \(L_i \coloneqq b_i+a\mathbb{F}_p\) and \(v_i \coloneqq \mathbf{1}_{L_0}-\mathbf{1}_{L_i}\). 
Then $v_0 = 0$. 
Lemma~\ref{lem:rmwords} shows that $v_i \in R^{(p)}_n$ for any $1 \leq i \leq p^{n-1}-1$. 
For any $i \in \{ 0, \dots,  p^{n-1}-1\}$ and any $j \in \{ 0, \dots,  p^{n-1}-1\}$ with $i \ne j$, the relation $b_i - b_j \not \in a \mathbb{F}_p$ holds, which implies that $L_i \cap L_j = \emptyset$. 
Thus, for any $i \in \{ 0, \dots,  p^{n-1}-1\}$ and any $j \in \{ 0, \dots,  p^{n-1}-1\}$ with $i \ne j$, the equalities 
\(
\mathrm{wt}(v_i-v_j)
=
\mathrm{wt}(\mathbf{1}_{L_j}-\mathbf{1}_{L_i})
=
2p
\) 
hold, which implies that $v_i - v_j \not \in C$ since $d_{\min}(C) > 2p$. 
Therefore, the relations 
\[
p^{\dim_{\mathbb{F}_p} R_n^{(p)}-\dim_{\mathbb{F}_p} C}
=
|R_n^{(p)}/C|
\geq \# \Set{ v_i+C | 0 \leq i \leq p^{n-1}-1}
= p^{n-1}
\]
hold, which implies the desired inequality.

\item
Theorem~\ref{thm:equiv}(c) shows that $d_{\min}(B_{f,n}^{(p)})>2p$. 
Thus, the lower bound follows from the statement (i). 
The upper bound follows from Lemma~\ref{lem:parameter B}.

\item
Let $f_d$ be a monomial GAPN function on $\mathbb{F}_q$ which is GEA equivalent to $f$. 
Proposition~\ref{prop:GEA B} implies that $\dim_{\mathbb{F}_p} B_{d,n}^{(p)} = \dim_{\mathbb{F}_p} B_{f,n}^{(p)}$. 
Thus, it suffices to consider the case $f=f_d$.
Put $W \coloneqq \operatorname{im} (T_{f_d}|_{R^{(p)}_n})$.
Since $B_{d,n}^{(p)}=\ker (T_{f_d}|_{R^{(p)}_n})$, the statement (ii) shows that $\dim_{\mathbb{F}_p} W = \dim_{\mathbb{F}_p} R^{(p)}_n - \dim_{\mathbb{F}_p} B^{(p)}_{d,n} \geq n-1$.
Put $K \coloneqq \mathbb{F}_p(\alpha^d)$, where $\alpha$ is a primitive element of $\mathbb{F}_q$. 
For any $x \in \mathbb{F}_q$, the relation $x^d \in K$ holds, which implies that $W \subseteq K$ (see Definition~\ref{def:B}(i)). 
Let $P \colon \mathbb{F}_q \to \mathbb{F}_q$ be the
$\mathbb{F}_p$-linear permutation given by $P(x)=\alpha x$.
For any $c \in R_n^{(p)}$, Lemma~\ref{lem:RM affine invariant}(i) shows that $\Pi_P c \in R_n^{(p)}$, which implies that 
\[
\alpha^d T_{f_d}(c) 
= \alpha^d \sum_{x \in \mathbb{F}_q} c_x x^d
= \sum_{x \in \mathbb{F}_q} c_x (\alpha x)^d
= \sum_{y \in \mathbb{F}_q} c_{\alpha^{-1} y} y^d
= T_{f_d}(\Pi_Pc) \in W.
\]
Thus, $W$ is a $K$-linear subspace of $K$, which implies that $W = K$ since $W \subseteq K$ and $\dim_{\mathbb{F}_p} W \geq n-1>0$. 
Since $n \geq 3$ and the relations 
\[
n-1 \leq \dim_{\mathbb{F}_p} W = [K \colon \mathbb{F}_p] 
\mid [\mathbb{F}_q \colon \mathbb{F}_p] = n
\]
hold, the equality $\dim_{\mathbb{F}_p} W = n$ holds, which implies the desired equality. 
\qedhere
\end{enumerate}
\end{proof}

\begin{proposition}
\label{prop:second}
Assume that $p \geq 3$ and $n \geq 3$, and let $f$ be a GAPN function on $\mathbb{F}_q$. 
Then
\[
d_{\min}(B_{f,n}^{(p)})
\geq
\begin{cases}
8      & \text{if } p=3,\\
3(p-1) & \text{if } p \geq 5.
\end{cases}
\]
\end{proposition}

\begin{proof}
Lemma~\ref{lem:Reed-Muller} and Theorem~\ref{thm:equiv}(c) show that \(d_{\min}(B_{f,n}^{(p)})>2p=d_{\min}(R_n^{(p)})\).
Since $B_{f,n}^{(p)}$ is a subcode of $R_n^{(p)}$, its minimum distance is at least the second weight of $R_n^{(p)}$.
Theorem~2 in \cite{Leducq2013} with $t=n-2$ and $s=p-2$ shows that the second weight of $R_n^{(p)}$ is $8$ if $p=3$ and $3(p-1)$ if $p \geq 5$.
Thus, the desired inequality holds. 
\end{proof}

\begin{remark}
Let $f$ be a GAPN function on $\mathbb{F}_q$.
Proposition~\ref{prop:rmrank}(i)--(ii) show that among all subcodes of $R_n^{(p)}$ with minimum distance greater than $2p$, the dimension of $B_{f,n}^{(p)}$ is either the maximum possible dimension or one less.
For $p \geq 3$ and $n \geq 3$, Proposition~\ref{prop:second} shows that in the Hamming metric, $B_{f,n}^{(p)}$ can correct any pattern of up to $3$ errors if $p=3$ and up to $(3p-5)/2$ errors if $p \geq 5$. 
\end{remark}

\section{Relation to the cyclic codes of Wang, Xiang and Feng}
\label{sec:WXF code}

Throughout this section, let $p$ be a prime number, let $n \geq 2$ be an integer and put $q \coloneqq p^n$.
Let $f \colon \mathbb{F}_q \to \mathbb{F}_q$ be a function.
For a positive integer $d$, put $f_d(x) \coloneqq x^d \in \mathbb{F}_p[x]$.
We use the primitive element $\alpha$ of $\mathbb{F}_q$ fixed in Subsection~\ref{subsec:coding theory}.

\subsection{Cyclic codes from Ding's construction}
\label{subsec:Ding method}

Wang, Xiang and Feng~\cite{WXF2026} used Ding's method~\cite[Section~3.1]{Ding2013} to construct cyclic codes from cryptographic functions over finite fields.
In Section~5 of their paper, they studied two families of $p$-ary cyclic codes arising from GAPN functions, focusing on their generator polynomials, dimensions and minimum distances.
In Section~\ref{sec:main 1}, we associated two codes with a function over a finite field to characterize the GAPN property.
In this section, we examine how these codes are related to those of Wang, Xiang and Feng.

We first recall Ding's construction.
Put $N \coloneqq q-1$.
Define an $\mathbb{F}_p$-valued periodic sequence by
\[
s_j \coloneqq \operatorname{Tr}_{q/p}\bigl(f(\alpha^j+1)\bigr)
\quad (0 \leq j<N)
\]
and extend it periodically with period $N$. 
Put
\[
S(Z) \coloneqq \sum_{j=0}^{N-1} s_j Z^j \in \mathbb{F}_p[Z].
\]
Ding's construction associates with this sequence the $p$-ary cyclic code of length $N$ given by the ideal
\[
\mathcal{C}_f
\coloneqq
\left(
  \frac{Z^N-1}{\gcd\bigl(S(Z),Z^N-1\bigr)}
\right)
\quad\text{in } \mathbb{F}_p[Z]/(Z^N-1).
\]
Let $\mathcal{C}_f^*$ denote the \emph{reciprocal code} of $\mathcal{C}_f$, obtained by applying the coordinate permutation $j \mapsto -j$ modulo $N$. 
Thus, $\mathcal{C}_f$ and $\mathcal{C}_f^*$ have the same dimension and minimum distance.

To compare $\mathcal{C}_f^*$ with the codes introduced in Section~\ref{sec:main 1}, we give the following parity-check equations for $\mathcal{C}_f^*$.

\begin{proposition}
\label{prop:Ding}
For any function $f \colon \mathbb{F}_q \to \mathbb{F}_q$, the following equality holds: 
\[
\mathcal{C}_f^*
=
\Set{
  c \in \mathbb{F}_p^{\mathbb{F}_q^{\times}}
  |
  \operatorname{Tr}_{q/p}\!
  \left(\sum_{x \in \mathbb{F}_q^{\times}} c_x f(ax+1)\right)=0
  \text{ for any } a \in \mathbb{F}_q^{\times}
}.
\]
\end{proposition}

\begin{proof}
By the definition of $\mathcal{C}_f$, a polynomial $c(Z) \in \mathbb{F}_p[Z]/(Z^N-1)$ belongs to $\mathcal{C}_f$ if and only if
\[
S(Z)c(Z) \equiv 0 \mod (Z^N-1).
\]
Since the coordinate permutation $j \mapsto -j$ sends $c(Z)$ to $c(Z^{-1})$ in the quotient ring, a polynomial $c(Z)$ belongs to $\mathcal{C}_f^*$ if and only if
\[
S(Z)c(Z^{-1}) \equiv 0 \mod (Z^N-1).
\]
Write $c(Z)=\sum_{j=0}^{N-1} c_{\alpha^j} Z^j$. 
For any $0 \leq t \leq N-1$, the coefficient of $Z^t$ in $S(Z)c(Z^{-1})$ after reduction modulo $Z^N-1$ is
\begin{align*}
\sum_{j=0}^{N-1} c_{\alpha^j} s_{t+j}
&=
\sum_{j=0}^{N-1} c_{\alpha^j}
\operatorname{Tr}_{q/p}\bigl(f(\alpha^{t+j}+1)\bigr)
=
\operatorname{Tr}_{q/p}\!
\left(\sum_{x \in \mathbb{F}_q^{\times}} c_x f(\alpha^t x+1)\right).
\end{align*}
Therefore, the desired equality holds. 
\end{proof}

\subsection{Code comparisons for monomial and binomial GAPN functions}
\label{subsec:monomial GAPN code algdeg p}

Definition~\ref{def:GAPN code}(i) and Lemma~\ref{lem:RM orthogonality}(ii) show that for any $c=(c_x)_{x\in\mathbb{F}_q}\in R_n^{(p)}$, the punctured word $\pi_0(c)$ belongs to $E_{d,n}^{(p)}$ if and only if \(\sum_{x\in\mathbb{F}_q^\times} c_x x^d=0\).

We now give a similar criterion for $\mathcal{C}_{f_d}^*$
when $n \geq 3$ and $f_d$ is a GAPN function on
$\mathbb{F}_q$ with $d^\circ(f_d)=p$.

\begin{proposition}
\label{prop:Ding algdeg p}
Let $n \geq 3$, and assume that $f_d$ is a GAPN function on $\mathbb{F}_q$ with $d^\circ(f_d)=p$.
\begin{enumerate}[(i)]
\item
For any $c=(c_x)_{x\in\mathbb{F}_q}\in R_n^{(p)}$, the punctured word $\pi_0(c)$ belongs to $\mathcal{C}_{f_d}^*$ if and only if
\[
n\sum_{x\in\mathbb{F}_q^\times} c_x=0
\quad \mbox{and} \quad
\sum_{x\in\mathbb{F}_q^\times} c_x x^d=0.
\]

\item
The following equality holds:
\[
\mathcal{C}_{f_d}^* \cap \pi_0(R_n^{(p)})
=
\begin{cases}
\pi_0(B_{d,n}^{(p)})
& \text{if } p\mid n,\\[2mm]
\pi_0 \left( \Set{c\in B_{d,n}^{(p)} | c_0=0} \right)
& \text{if } p\nmid n.
\end{cases}
\]
\end{enumerate}
\end{proposition}

\begin{proof}
Since $f_d$ has algebraic degree $p$, we may choose the representative of $d$ modulo $q-1$ satisfying $1 \leq d < q-1$ and $w_p(d)=p$.
Let $c=(c_x)_{x \in \mathbb{F}_q} \in R_n^{(p)}$. 
Lemma~\ref{lem:RM orthogonality}(ii) shows that for any $1 \leq e \leq q-2$ with $w_p(e) \leq p-1$, the equality \(\sum_{x \in \mathbb{F}_q^{\times}} c_x x^e=0\) holds. 
Lucas's theorem shows that if $0<e<d$ and $\binom{d}{e} \not\equiv 0 \mod p$, then $w_p(e) \leq w_p(d)-1=p-1$.
Thus, for any $a \in \mathbb{F}_q^{\times}$, the following equalities hold: 
\begin{align*}
\sum_{x \in \mathbb{F}_q^{\times}} c_x(ax+1)^d
&=
\sum_{e=0}^{d} \binom{d}{e} a^e \sum_{x \in \mathbb{F}_q^{\times}} c_x x^e
=
\sum_{x \in \mathbb{F}_q^{\times}} c_x
+
a^d \sum_{x \in \mathbb{F}_q^{\times}} c_x x^d.
\end{align*}
Put
\[
s \coloneqq \sum_{x \in \mathbb{F}_q^{\times}} c_x \in \mathbb{F}_p
\quad \mbox{and} \quad 
u \coloneqq \sum_{x \in \mathbb{F}_q^{\times}} c_x x^d \in \mathbb{F}_q.
\]
\begin{enumerate}[(i)]
\item 
Let us show that $\pi_0(c) = (c_x)_{x \in \mathbb{F}_q^{\times}} \in \mathcal{C}_{f_d}^*$ if and only if $ns=0$ and $u=0$.
Since $\operatorname{Tr}_{q/p}(s)=ns$, Proposition~\ref{prop:Ding} shows that $\pi_0(c) \in \mathcal{C}_{f_d}^*$ if and only if 
\(
ns+\operatorname{Tr}_{q/p}(a^d u)=0
\) 
for any $a \in \mathbb{F}_q^{\times}$. 
Thus, the equalities $ns=0$ and $u=0$ imply that $\pi_0(c) \in \mathcal{C}_{f_d}^*$. 
Let us show the converse. 
Assume that $\pi_0(c) \in \mathcal{C}_{f_d}^*$.
Since $1 \leq d < q-1$, the equality $\sum_{a \in \mathbb{F}_q^{\times}} a^d=0$ holds, which implies that 
\[
0 = 
\sum_{a \in \mathbb{F}_q^{\times}} \left( ns+\operatorname{Tr}_{q/p}(a^d u) \right) 
= (q-1)ns + \operatorname{Tr}_{q/p} \left( u \sum_{a \in \mathbb{F}_q^{\times}} a^d \right) = (q-1)ns. 
\]
Since $p \nmid (q-1)$, the equality $ns=0$ holds. 
Thus, the equality \(\operatorname{Tr}_{q/p}(a^d u)=0\) holds for any \(a \in \mathbb{F}_q^{\times}\).
Proposition~\ref{prop:rmrank}(iii) implies that $T_{f_d}(R_n^{(p)})=\mathbb{F}_q$.
Definition~\ref{def:B}(i) shows that 
\(T_{f_d}(R_n^{(p)}) \subseteq \operatorname{span}_{\mathbb{F}_p}\Set{a^d | a \in \mathbb{F}_q^{\times}} \subseteq \mathbb{F}_q \). 
Thus, the equality \(\operatorname{span}_{\mathbb{F}_p}\Set{a^d | a \in \mathbb{F}_q^{\times}} = \mathbb{F}_q\) holds. 
Since the trace pairing $\mathbb{F}_q \times \mathbb{F}_q \to \mathbb{F}_p$, $(x,y) \mapsto \operatorname{Tr}_{q/p}(xy)$ is non-degenerate, the equality $u = 0$ holds. 

\item 
Since $T_{f_d}(c)=u$, the equality $u=0$ holds if and only if $c\in B_{d,n}^{(p)}$. 
If $p\mid n$, then $ns=0$ for any $s\in\mathbb{F}_p$. 
Thus, the desired equality follows from the statement (i) in this case. 
Assume that $p\nmid n$. 
Then $ns=0$ if and only if $s=0$. 
Lemma~\ref{lem:RM orthogonality}(i) shows that $c_0=-s$. 
Thus, the desired equality also follows from the statement (i) in this case. 
\qedhere
\end{enumerate}
\end{proof}

We now compare the codes introduced in this paper with the reciprocal codes associated with two families of GAPN functions studied by Wang, Xiang and Feng.
For the generalized Gold monomials, we apply Proposition~\ref{prop:Ding algdeg p}(ii) to show that the reciprocal code lies between two codes arising from our constructions (see Example~\ref{ex:Generalized Gold monomials}).
For the binomial GAPN functions, we show that the intersection of the reciprocal code with $\pi_0(R_n^{(p)})$ is the largest cyclic subcode of $\pi_0(B_{f,n}^{(p)})$ (see Example~\ref{Binomial GAPN functions}).

\begin{example}
\label{ex:Generalized Gold monomials}
Let $p$ be an odd prime number, let $n \geq 3$ and let $i$ be an integer with $1 \leq i<n$ and $\gcd(i,n)=1$.
Put $d \coloneqq p^i+p-1$ and consider the monomial $f_d(x)=x^d$.
Theorem~3.4 in \cite{KT2017} shows that $f_d$ is a GAPN function on $\mathbb{F}_{q}$.
Lemma~5.2 in \cite{WXF2026} shows that the generator polynomial of $\mathcal{C}_{f_d}^*$ is divisible by both $m_{\alpha^{p-1}}(Z)$ and $m_{\alpha^d}(Z)$. 
Corollary~\ref{cor:cyclic monomial} shows that the least common multiple of these two polynomials generates $E_{d,n}^{(p)}$.
Thus, the relation \(\mathcal{C}_{f_d}^* \subseteq E_{d,n}^{(p)}\) holds. 
Lemma~5.2 in \cite{WXF2026} also shows that the redundancy of $\mathcal{C}_{f_d}^*$ is $(2p-3)n$ if $p \mid n$ and $(2p-3)n+1$ if $p \nmid n$.
Since $p \geq 3$, this redundancy is greater than $2n$. 
Lemma~\ref{lem:redundancybound} shows that $\rho(E_{d,n}^{(p)}) \leq 2n$.
Thus, the above inclusion is strict.
Since $w_p(d)=p$, Proposition~\ref{prop:Ding algdeg p}(ii) is applicable.
If $p \mid n$, then 
\[
\pi_0 \left( B_{d,n}^{(p)} \right)
\subseteq \mathcal{C}_{f_d}^*
\subsetneq E_{d,n}^{(p)}.
\]
If $p \nmid n$, then 
\[
\pi_0 \left( \Set{c \in B_{d,n}^{(p)} | c_0=0} \right)
\subseteq \mathcal{C}_{f_d}^*
\subsetneq E_{d,n}^{(p)}.
\]
\end{example}

\begin{example}
\label{Binomial GAPN functions}
Let $p$ be an odd prime number, let $n \geq 3$ be an odd integer and let $i$ be an integer with $1 \leq i \leq (n-1)/2$ and $\gcd(i,n)=1$.
Put
\[
d_1 \coloneqq p^i+p-1
\quad \mbox{and} \quad 
d_2 \coloneqq p^{n-i}+p-1,
\]
and consider the binomial $f(x)=x^{d_1}-x^{d_2}$.
Proposition~3.5 in \cite{KT2017} shows that $f$ is a GAPN function on $\mathbb{F}_{q}$.
Lemma~5.5 in \cite{WXF2026} shows that the generator polynomial of $\mathcal{C}_f^*$ is
\[
\prod_{t=2}^{p-1}
m_{\alpha^{p^i+t}}(Z)\,m_{\alpha^{p^{n-i}+t}}(Z).
\]
Let $c \in \mathbb{F}_p^{\mathbb{F}_q^{\times}}$. 
Then $ c \in \mathcal{C}_f^*$ if and only if \(S_{f_{p^i+t}}(c)=S_{f_{p^{n-i}+t}}(c)=0\) for any \(2 \leq t \leq p-1\).
For any $2 \leq t \leq p-2$, the relations 
\(w_p(p^i+t)=w_p(p^{n-i}+t)=t+1 \leq p-1\)
hold. 
Thus, Lemma~\ref{lem:RM orthogonality}(ii) shows that 
\[
\mathcal{C}_f^* \cap \pi_0(R_n^{(p)})
=
\Set{
  c \in \pi_0(R_n^{(p)})
  |
  S_{f_{d_1}}(c)=S_{f_{d_2}}(c)=0
}.
\]
Definition~\ref{maximal cyclic} shows that 
\[
E_{f,n}^{(p),\mathrm{cyc}}
=
\Set{
  c \in \mathbb{F}_p^{\mathbb{F}_q^{\times}}
  |
  S_{p-1}(c)=S_{f_{d_1}}(c)=S_{f_{d_2}}(c)=0
}.
\]
Lemma~\ref{lem:RM orthogonality}(ii) also shows that
$S_{p-1}(c)=0$ for any $c \in \pi_0(R_n^{(p)})$.
Thus, Corollary~\ref{cor:puncturing max cyc} shows that
\[
\mathcal{C}_f^* \cap \pi_0(R_n^{(p)})
=
\pi_0(R_n^{(p)}) \cap E_{f,n}^{(p),\mathrm{cyc}}
=
\bigcap_{t=0}^{q-2} T^t\bigl(\pi_0(B_{f,n}^{(p)})\bigr).
\]
Therefore, the intersection of $\mathcal{C}_f^*$ with the punctured Reed--Muller code is the largest cyclic subcode of $\pi_0(B_{f,n}^{(p)})$.
\end{example}

\section*{Declaration on the use of generative AI}

In conducting this research, the author used ChatGPT (OpenAI) to help develop the code constructions, formulate some of the results, develop and examine mathematical arguments and proofs and search the relevant literature.
The author also used ChatGPT to help draft parts of the manuscript, translate it into English and improve its organization and wording.
The author reviewed the generated content and revised it where necessary.
The author takes full responsibility for the final content of the paper, including all mathematical claims, proofs and citations.

\bibliographystyle{amsplain}
\bibliography{bibfile}

\providecommand{\bysame}{\leavevmode\hbox to3em{\hrulefill}\thinspace}
\providecommand{\MR}{\relax\ifhmode\unskip\space\fi MR }
\providecommand{\MRhref}[2]{%
  \href{http://www.ams.org/mathscinet-getitem?mr=#1}{#2}
}
\providecommand{\href}[2]{#2}
\begin{thebibliography}{10}

\bibitem{CCZ1998}
Claude Carlet, Pascale Charpin, and Victor Zinoviev, \emph{Codes, bent
  functions and permutations suitable for {DES}-like cryptosystems}, Designs,
  Codes and Cryptography \textbf{15} (1998), no.~2, 125--156.

\bibitem{DGMW1970}
Philippe Delsarte, Jean-Marie Goethals, and Florence~Jessie MacWilliams,
  \emph{On generalized {Reed-Muller} codes and their relatives}, Information
  and Control \textbf{16} (1970), no.~5, 403--442.

\bibitem{Ding2013}
Cunsheng Ding, \emph{Cyclic codes from some monomials and trinomials}, SIAM
  Journal on Discrete Mathematics \textbf{27} (2013), no.~4, 1977--1994.

\bibitem{DMMPW2003}
Hans Dobbertin, Donald Mills, Eva~Nuria M{\"u}ller, Alexander Pott, and
  Wolfgang Willems, \emph{{APN} functions in odd characteristic}, Discrete
  Mathematics \textbf{267} (2003), no.~1--3, 95--112.

\bibitem{Edel2010}
Yves Edel, \emph{On some representations of quadratic {APN} functions and
  dimensional dual hyperovals}, RIMS K{\^o}ky{\^u}roku \textbf{1687} (2010),
  118--130.

\bibitem{HM2011}
Fernando Hernando and Gary McGuire, \emph{Proof of a conjecture on the sequence
  of exceptional numbers, classifying cyclic codes and {APN} functions},
  Journal of Algebra \textbf{343} (2011), no.~\!1, 78--92.

\bibitem{KM2026}
Masamichi Kuroda and Kentaro Mitsui, \emph{Geometric characterization of
  {$p$}-exceptional monomial {GAPN} functions}, arXiv preprint
  arXiv:2608.08969v2 (2026).

\bibitem{KT2017}
Masamichi Kuroda and Shuhei Tsujie, \emph{A generalization of {APN} functions
  for odd characteristic}, Finite Fields and Their Applications \textbf{47}
  (2017), 64--84.

\bibitem{Leducq2012}
Elodie Leducq, \emph{A new proof of {Delsarte}, {Goethals} and {Mac Williams}
  theorem on minimal weight codewords of generalized {Reed--Muller} codes},
  Finite Fields and Their Applications \textbf{18} (2012), no.~3, 581--586.

\bibitem{Leducq2013}
\bysame, \emph{Second weight codewords of generalized {Reed-Muller} codes},
  Cryptography and Communications \textbf{5} (2013), no.~4, 241--276.

\bibitem{LingXing2004}
San Ling and Chaoping Xing, \emph{Coding theory: A first course}, Cambridge
  University Press, Cambridge, 2004.

\bibitem{Nyberg1994differentially}
Kaisa Nyberg, \emph{Differentially uniform mappings for cryptography}, Advances
  in Cryptology---{EUROCRYPT} '93 (Berlin, Heidelberg) (Tor Helleseth, ed.),
  Lecture Notes in Computer Science, vol. 765, Springer, 1994, pp.~55--64.

\bibitem{OS2021}
Ferruh {\"O}zbudak and Ana S\u{a}l\u{a}gean, \emph{New generalized almost
  perfect nonlinear functions}, Finite Fields and Their Applications
  \textbf{70} (2021), 101796.

\bibitem{WXF2026}
Yan-Ping Wang, Kaifeng Xiang, and Dengguo Feng, \emph{Constructing infinite
  families of cyclic codes utilizing cryptographic functions over finite
  fields}, Discrete Mathematics \textbf{349} (2026), no.~12, 115302.

\end{thebibliography}

\end{document}